\documentclass[11pt,a4paper]{article}
\usepackage[a4paper,margin=1.05in,includefoot]{geometry}
\usepackage[T1]{fontenc}
\usepackage{lmodern}
\usepackage{iftex}
\ifPDFTeX
  \input{glyphtounicode}
\fi
\usepackage{amsmath,amssymb,amsthm,mathtools}
\usepackage[protrusion=false]{microtype}
\usepackage[hidelinks]{hyperref}
\theoremstyle{plain}
\newtheorem{theorem}{Theorem}[section]
\newtheorem{lemma}[theorem]{Lemma}
\newtheorem{proposition}[theorem]{Proposition}
\newtheorem{corollary}[theorem]{Corollary}
\theoremstyle{definition}
\newtheorem{definition}[theorem]{Definition}
\newtheorem{example}[theorem]{Example}
\theoremstyle{remark}
\newtheorem{remark}[theorem]{Remark}

\newcommand{\FF}{\mathbb{F}}
\newcommand{\ket}[1]{\lvert #1\rangle}
\newcommand{\bra}[1]{\langle #1\rvert}
\DeclareMathOperator{\mdeg}{mdeg}
\DeclareMathOperator{\bdeg}{bdeg}
\DeclareMathOperator{\Tr}{Tr}
\DeclareMathOperator{\len}{len}
\DeclareMathOperator{\dom}{dom}

\newcommand{\papertitle}{Quantum Search With Polynomial Extensions Over Finite Fields}
\title{\papertitle}
\author{
  \normalsize Isaac Barouch Essayag\\[0.45em]
  \small MIGAL--Galilee Research Institute, Kiryat Shmona, Israel\\
  \small Tel-Hai University of Kiryat Shmona in the Galilee, Israel\\[0.25em]
  \small\href{mailto:isaac.es@migal.org.il}{\texttt{isaac.es@migal.org.il}}\\[1.15em]
  \normalsize Aryeh Lev Zabokritskiy (Yohananov)\\[0.45em]
  \small Department of Computer Science, MIGAL--Galilee Research Institute,\\
  \small Kiryat Shmona, Israel, and Department of Computer Science, Tel-Hai\\
  \small University of Kiryat Shmona in the Galilee, Kiryat Shmona, Israel\\[0.25em]
  \small\href{mailto:yuhanalev@telhai.ac.il}{\texttt{yuhanalev@telhai.ac.il}}\\[0.35em]
  \small ORCID: \href{https://orcid.org/0000-0003-3151-6192}{0000-0003-3151-6192}
}
\date{}
\hypersetup{pdftitle={\papertitle},pdfauthor={Isaac Barouch Essayag, Aryeh Lev Zabokritskiy (Yohananov)},pdflang={en}}
\begin{document}
\maketitle

\begin{abstract}
\microtypesetup{expansion=false}
Aaronson and Wigderson asked whether quantum search still requires exponentially many queries when an algorithm can evaluate a polynomial extension outside the Boolean cube. For a Boolean table with one mark among $N=2^n$ entries, we prove a tight $\Theta(\sqrt N)$ bound even for learning the first bit of the marked address. The bound holds for every $c\ge2$ when the algorithm must succeed for all extensions of degree at most $c$ in each variable, chosen separately over each finite field. We use the first bit to construct a computable Boolean oracle $A$ and a computable extension $\tilde A$ of individual degree at most two over every finite field such that \mbox{$\mathrm{UP}^{A}\cap\mathrm{coUP}^{A}\not\subseteq\mathrm{BQP}^{\tilde A}$}. Both proofs use a locality property of random extensions. For arbitrary tables, the same property lets us simulate $T$ extension queries with $O(T^2)$ standard queries. The simulation reproduces the final state averaged over independent uniform extensions of individual degree at most two.
\end{abstract}



\section{Introduction}\label{sec:intro}

Can a quantum algorithm speed up search by querying a polynomial extension of the input? Suppose that exactly one of the $N=2^n$ entries of a Boolean table is marked. Its address is a string of $n$ bits. Grover's algorithm finds the address in $O(\sqrt N)$ queries~\cite{Grover1996}, and this is optimal up to a constant factor~\cite{BennettBBV1997,Zalka1999}.

Aaronson and Wigderson~\cite{AaronsonWigderson2008eccc} asked what happens if the algorithm can also evaluate a polynomial over a finite field that agrees with the table on the Boolean cube. The polynomial may have degree at most $c$ in each variable. The algorithm can query it at any point over the field, in superposition, and must succeed for every allowed choice of the polynomial.

For $c=1$, consider a two-bit address over the field with three elements. Set the first variable to $1$. If the mark starts with $0$, the remaining polynomial has degree at most one and vanishes at $0$ and $1$, hence everywhere. If the mark starts with $1$, the polynomial is $x$ or $1-x$. Both equal $2$ at $x=2$, so one query at $(1,2)$ reveals the first bit. In any dimension, set the chosen coordinate to $1$ and the others to a field element outside $\{0,1\}$, if available. The answer is nonzero exactly when the chosen bit is $1$. This is a variant of an observation of Juma et al.~\cite{AaronsonWigderson2008eccc,JumaKRS2009}.

\subsection{Quantum search}\label{sec:results}

At degree two the same table admits many extensions. Over the three-element field, interpolation allows arbitrary values outside the cube. Over a field with at least five elements, fix all but one coordinate at Boolean values. Evaluations at three distinct non-Boolean values of the remaining coordinate determine both table entries on that line by quadratic interpolation.

Aaronson and Wigderson~\cite{AaronsonWigderson2008eccc} proved that even randomized classical algorithms need $\Omega(N)$ queries to decide whether a mark exists when $c=2$. Their quantum lower bound concerned Disjointness, where one asks whether two tables have a mark in common. They left open whether a quantum or Merlin--Arthur algorithm needs exponentially many queries in $n$ just to find a mark in one table.

As in the model of Aaronson and Wigderson~\cite{AaronsonWigderson2008eccc}, each finite field has its own fixed extension, with no agreement required outside the cube. In our model the algorithm may use any nonempty finite collection of finite fields, so our lower bounds also hold for a single field. A query adds the value to an answer register and may be in superposition over both fields and points. We require success probability at least $2/3$ for every input and every allowed choice of extensions.

\begin{theorem}[Quantum search]\label{thm:search}
For every $c\ge2$, finding the unique marked address and learning its first bit both have quantum algebraic query complexity $\Theta(\sqrt N)$, uniformly over the choice of fields.
\end{theorem}

Grover's algorithm uses only Boolean points, so querying outside the cube can save at most a constant factor. This answers the quantum part of the question of Aaronson and Wigderson~\cite{AaronsonWigderson2008eccc} over finite fields.

\subsection{An oracle separation}\label{sec:separation}

The first bit is as hard to find as the whole address, yet either value has a unique certificate. To see how this gives a language, put one marked address at each positive length $n$. Include $1^n$ in the language exactly when that address starts with $1$. A verifier for either answer guesses the address and checks the mark and the first bit. Only one guess can pass.

Here $\mathrm{UP}$ denotes nondeterministic polynomial time with at most one accepting computation on each input, and $\mathrm{coUP}$ consists of the complementary languages.

Menda and Watrous~\cite{MendaWatrous2018} used this first-bit problem with ordinary oracle access to separate $\mathrm{UP}\cap\mathrm{coUP}$ from quantum statistical zero knowledge. In the algebrization framework of Aaronson and Wigderson~\cite{AaronsonWigderson2008eccc,AaronsonWigderson2009}, the verifier reads the Boolean oracle $A$ while the quantum machine can query its polynomial extension $\tilde A$. The degree-one test would give the quantum machine the answer in a single query over a field with more than two elements.

Theorem~\ref{thm:search} allows the hard extension to depend on the algorithm and the input length. An oracle separation requires one pair for all machines at once. We obtain a computable pair by bounding the average success for a random mark and controlling the correlations that arise when a query addresses several lengths in superposition.

\begin{theorem}[Oracle separation]\label{thm:separation}
There is a computable Boolean oracle $A$ with one mark at each positive length and a computable extension $\tilde A$ of individual degree at most two over every finite field such that
\[
 \mathrm{UP}^{A}\cap\mathrm{coUP}^{A}\not\subseteq\mathrm{BQP}^{\tilde A}.
\]
The language of strings $1^n$ for which the length-$n$ mark starts with $1$ witnesses the separation.
\end{theorem}

For this pair, the success probability of every polynomial-time quantum machine, averaged over inputs $1^1,\ldots,1^m$, tends to $1/2$ as $m$ grows. The corresponding inclusion without oracles remains open.

\subsection{What random extensions reveal}\label{sec:previous}

A unique mark makes the verifier unambiguous. The quantum lower bound rests on a locality property of random extensions of \emph{arbitrary} Boolean tables. We derive it from an argument of Aaronson and Wigderson~\cite{AaronsonWigderson2008eccc}.

In each field, independently choose a uniformly random polynomial of degree at most two in each variable that agrees with the table. Keep it fixed throughout the computation. For any $k$ points, the joint distribution of the answers depends on at most $k$ table entries. The points alone determine which entries matter.

A quantum query can involve all points at once. Locality becomes useful when we expand the acceptance probability. Each term involves at most $2T$ answers after $T$ queries, so its average depends on at most $2T$ table entries. We thus recover for the averaged acceptance probability the degree bound of Beals et al.~\cite{BealsBCMW2001} for standard queries.

The averaged acceptance probability lies in $[0,1]$ on every Boolean table, even outside the promise. For a partial Boolean function, consider all real polynomials with this property that approximate the function within $1/3$ on its domain. Their minimum degree is its \emph{bounded approximate degree}.

\begin{theorem}[Degree bound]\label{thm:degree}
For $c\ge2$, the number of extension queries needed to compute any partial Boolean function is at least half its bounded approximate degree.
\end{theorem}

On a table with one mark, summing the entries whose addresses start with $1$ gives the first bit exactly. We prove that requiring boundedness on all tables raises the necessary degree from one to order $\sqrt N$ and gives the search lower bound.

This argument controls one acceptance probability. To simulate sampling we need to reproduce the whole output distribution. We do so by applying locality to the quantum state before measurement.

Our simulator keeps a quantum record of the queries so that different query histories can still interfere. This idea comes from work on compressed oracles~\cite{FoxmanLMNW2026,GrinkoYoshida2025,Zhandry2019record}. Here the random extension must agree with an unknown table. Locality tells us which entries of that table to read as we update the record.

\begin{theorem}[Simulation]\label{thm:sim}
For every quantum algorithm making $T$ extension queries, there is a simulator using $2T(T+1)$ standard queries. On every Boolean table, the simulator reproduces on the original registers the algorithm's final state averaged over the independent random extensions above.
\end{theorem}

Consequently, for $c\ge2$, a task solvable with $T$ queries for every allowed extension can be solved with $O(T^2)$ standard queries whenever the acceptable output distributions form a convex set. This includes finding any valid solution and sampling to a prescribed accuracy in total variation distance. For search alone, simulation gives only an $\Omega(N^{1/4})$ lower bound. The degree argument gives the tight bound.

Updating the record at step $t$ can require reading $\Omega(t)$ entries. Suppose only the record and the algorithm's registers persist between steps. For some algorithms, we prove that reproducing the intermediate states of our simulator requires $\Omega(T^2)$ standard queries in total, even with small error at each step. Whether $O(T)$ queries suffice for the averaged final state remains open.

In the appendix we show that requiring the extensions to agree on a common subfield can invalidate both the search and degree bounds.

For the Merlin--Arthur ($\mathrm{MA}$) question of Aaronson and Wigderson~\cite{AaronsonWigderson2008eccc}, the choice of the claim to be verified matters. Merlin can supply a marked address, which Arthur checks in one Boolean query. We prove that, for $c\ge2$, verifying the absence of a mark with an $s$-bit proof requires $\Omega(N/(s+1))$ queries, even if at most one point is marked. The case of extensions over the integers~\cite{AaronsonWigderson2008eccc} lies outside our results.

Section~\ref{sec:prelim} sets out the query models. Sections~\ref{sec:locality} and~\ref{sec:polynomial} establish locality and the degree bound. Section~\ref{sec:search} applies them to search and the oracle separation. Section~\ref{sec:simulation} gives the simulation and its limitations. Section~\ref{sec:conclusion} closes with open questions.

\section{Preliminaries}\label{sec:prelim}

\subsection{Notation}\label{sec:notation}

Throughout, $n\ge1$ and $N\coloneqq2^n$. Boolean points are denoted $z,w\in\{0,1\}^n$, and $w_1$ is the first bit of $w$. A Boolean function $A\colon\{0,1\}^n\to\{0,1\}$ is identified with its truth table $(A(z))_{z\in\{0,1\}^n}\in\{0,1\}^N$, and the $N$ entries $A(z)$ serve as the variables of real polynomials on $\{0,1\}^N$. For $w\in\{0,1\}^n$ the point function $\mathbf 1_w$ equals $1$ at $w$ and $0$ elsewhere, and $\mathbf 0$ is the zero function. Square brackets around a condition denote its indicator: $[z=w]$ is $1$ if $z=w$ and $0$ otherwise.

Finite fields are denoted $\FF$. We identify the integers $0$ and $1$ with the elements $0$ and $1$ of $\FF$, so that $\{0,1\}^n\subseteq\FF^n$ and the values $A(z)$ can be read in $\FF$.

Hilbert spaces are complex and finite-dimensional. For a finite set $J$, the space $\mathbb C^J$ has the orthonormal basis $(\ket j)_{j\in J}$.

\subsection{The Boolean query model}\label{sec:boolean}

The \emph{standard query} to $A$ is the XOR query
\[
O_A\ket{z,b}\coloneqq\ket{z,b\oplus A(z)},\qquad z\in\{0,1\}^n,\ b\in\{0,1\},
\]
on $\mathbb C^{\{0,1\}^n}\otimes\mathbb C^{\{0,1\}}$. A \emph{Boolean query algorithm} acts on a Hilbert space that contains one or more such register pairs if it makes any queries. Starting from a fixed unit vector, it applies the oracle $O_A$ a fixed number of times, each time to a designated pair of registers, interleaved with unitaries that do not depend on $A$, and it ends with a projective measurement; the number of applications of $O_A$ is its number of queries. Swaps that do not depend on $A$ reduce several designated pairs to a single one, so this model is the standard query model.

A \emph{partial function} $f$ is a map from a set $\dom(f)\subseteq\{0,1\}^N$ to a finite set; it is a \emph{partial Boolean function} if its values lie in $\{0,1\}$, and it is \emph{total} if $\dom(f)=\{0,1\}^N$. The bounded-error quantum query complexity $Q(f)$ is the least number of queries of a Boolean query algorithm that outputs $f(A)$ with probability at least $2/3$ for every $A\in\dom(f)$. The problems of Theorem~\ref{thm:search} have the domain $\{\mathbf 1_w : w\in\{0,1\}^n\}$, and
\[
\mathrm{SEARCH}_n(\mathbf 1_w)\coloneqq w,\qquad \mathrm{FIRSTBIT}_n(\mathbf 1_w)\coloneqq w_1 .
\]

\subsection{Polynomials and extensions}\label{sec:polys}

Let $\FF$ be a finite field. Polynomials over $\FF$ are formal polynomials in the variables $x=(x_1,\dots,x_n)$, and a polynomial $g$ induces the function $\FF^n\to\FF$, $y\mapsto g(y)$. Over the field with two elements, distinct polynomials can induce the same function; Lemma~\ref{lem:structure} below shows that this does not happen for multiquadratic polynomials over larger fields. The \emph{multidegree} $\mdeg(g)$ is the largest degree of a single variable in $g$, as in \cite{AaronsonWigderson2008eccc}; $g$ is \emph{multilinear} if $\mdeg(g)\le1$ and \emph{multiquadratic} if $\mdeg(g)\le2$. For $z\in\{0,1\}^n$ we use the standard multilinear indicator polynomial
\[
\delta_z(x)\coloneqq\prod_{i\colon z_i=1}x_i\prod_{i\colon z_i=0}(1-x_i).
\]
We write $\mathcal Q_{\FF}$ for the $\FF$-vector space of multiquadratic polynomials over $\FF$; its monomials of degree at most two in each variable form a basis, so $\dim\mathcal Q_{\FF}=3^n$. The kernel of restriction to the Boolean cube is
\[
K_{\FF}\coloneqq\{g\in\mathcal Q_{\FF} : g(z)=0\text{ for all }z\in\{0,1\}^n\},
\]
and the \emph{multilinear extension} of $A$ over $\FF$ is $L_{\FF} A\coloneqq\sum_{z\in\{0,1\}^n}A(z)\,\delta_z$.

\begin{definition}[Extension oracles]\label{def:extension}
Let $A\colon\{0,1\}^n\to\{0,1\}$, let $\FF$ be a finite field, and let $c\ge1$ be an integer. An \emph{extension of $A$ over $\FF$ with cap $c$} is a function $\tilde A_{\FF}\colon\FF^n\to\FF$ induced by a polynomial $g$ over $\FF$ with $\mdeg(g)\le c$ and $g(z)=A(z)$ for all $z\in\{0,1\}^n$. Let $\mathcal F$ be a nonempty finite set of finite fields. An \emph{extension oracle of $A$ over $\mathcal F$ with cap $c$} is a family $\tilde A=(\tilde A_{\FF})_{\FF\in\mathcal F}$ in which each $\tilde A_{\FF}$ is an extension of $A$ over $\FF$ with cap $c$.
\end{definition}

As in \cite{AaronsonWigderson2008eccc}, no relation is required between the extensions over distinct fields. We identify isomorphic finite fields, so that $\mathcal F$ contains at most one field of each order. The results of this paper and their proofs apply without change to a finite family of finite fields in which a field occurs several times, with no relation required between the extensions over its copies. For the set $\mathcal F$ we put
\[
\mathcal Q\coloneqq\prod_{\FF\in\mathcal F}\mathcal Q_{\FF},\qquad K\coloneqq\prod_{\FF\in\mathcal F}K_{\FF},\qquad LA\coloneqq(L_{\FF} A)_{\FF\in\mathcal F}\in\mathcal Q .
\]
The additive group $\mathcal Q$ contains the subgroup $K$ and the element $LA$.

\subsection{The algebraic query model}\label{sec:algebraic}

Fix a nonempty finite set $\mathcal F$ of finite fields. The \emph{answer register} of a field $\FF$ is $\mathbb C^{\FF}$. The \emph{query register} is
\[
\mathcal H_{\mathrm{query}}\coloneqq\bigoplus_{\FF\in\mathcal F}\mathbb C^{\FF^n}\otimes\mathbb C^{\FF},
\]
with the orthonormal basis $\ket{\FF,y,u}$, where $\FF\in\mathcal F$, $y\in\FF^n$ and $u\in\FF$; the last component is the answer register of $\FF$. An algorithm also has a \emph{workspace} $\mathcal H_{\mathrm{work}}$ with a fixed orthonormal basis whose elements we write $\ket v$, and its total space is $\mathcal H\coloneqq\mathcal H_{\mathrm{query}}\otimes\mathcal H_{\mathrm{work}}$. For a family $g=(g_{\FF})_{\FF\in\mathcal F}$ of functions $g_{\FF}\colon\FF^n\to\FF$, for instance an extension oracle, the \emph{additive query} is the unitary
\begin{equation}\label{eq:query}
O_g\ket{\FF,y,u}\ket v\coloneqq\ket{\FF,y,u+g_{\FF}(y)}\ket v .
\end{equation}
It permutes the basis, so it is unitary. For $h\in\FF$ the translation $X_h$ is the unitary $\ket u\mapsto\ket{u+h}$ on $\mathbb C^{\FF}$; thus $O_g$ applies $X_{g_{\FF}(y)}$ to the answer register on the span of the vectors $\ket{\FF,y,u}\ket v$ with fixed $\FF$ and $y$. For a family of polynomials, such as an element of $\mathcal Q$, $O_g$ refers to the induced functions.

\begin{definition}[Algebraic query algorithms]\label{def:algorithm}
A \emph{$T$-query algorithm} $\mathcal A$ over $\mathcal F$ consists of a workspace $\mathcal H_{\mathrm{work}}$, unitaries $U_0,\dots,U_T$ on $\mathcal H$ that do not depend on the oracle, a unit vector $\ket0\in\mathcal H$, and a projective measurement $(\Pi_o)_{o\in\mathrm{Out}}$ on $\mathcal H$ with a finite set $\mathrm{Out}$ of outputs. Given a family $g$ as in \eqref{eq:query}, the algorithm prepares the final state
\[
\ket{\mathcal A(g)}\coloneqq U_T\,O_g\,U_{T-1}\,O_g\cdots U_1\,O_g\,U_0\ket0
\]
and outputs $o$ with probability $\Pr[\mathcal A^g=o]\coloneqq\lVert\Pi_o\ket{\mathcal A(g)}\rVert^2$.
\end{definition}

\begin{definition}[Algebraic query complexity]\label{def:complexity}
Let $f$ be a partial function and let $c\ge1$. A $T$-query algorithm $\mathcal A$ over $\mathcal F$, whose output set contains the values of $f$, \emph{computes $f$ over $\mathcal F$ with cap $c$} if $\Pr[\mathcal A^{\tilde A}=f(A)]\ge2/3$ for every $A\in\dom(f)$ and every extension oracle $\tilde A$ of $A$ over $\mathcal F$ with cap $c$. The \emph{quantum algebraic query complexity} $\tilde Q_{\mathcal F,c}(f)$ is the least $T$ for which such an algorithm exists.
\end{definition}

\begin{remark}[The model]\label{rem:model}
(i) For $\mathcal F=\{\FF\}$, $\tilde Q_{\mathcal F,c}(f)$ is our formalization of the measure $\tilde Q_{\FF,c}(f)$ of Aaronson and Wigderson \cite{AaronsonWigderson2008eccc}, who define the quantum measure by analogy with the deterministic one and fix no query operator. If $\mathcal F'\subseteq\mathcal F$ is nonempty, an algorithm over $\mathcal F'$ becomes an algorithm over $\mathcal F$ whose states have no component in the blocks of the other fields, and its success over $\mathcal F'$ implies success over $\mathcal F$; hence $\tilde Q_{\mathcal F,c}(f)\le\tilde Q_{\mathcal F',c}(f)$, and a lower bound for $\mathcal F$ is a lower bound for every nonempty subset of $\mathcal F$, in particular for every single field in $\mathcal F$.

(ii) The extensions of Aaronson and Wigderson \cite{AaronsonWigderson2008eccc} provide an extension over every finite field. An algorithm in our sense has a finite-dimensional query register and therefore addresses finitely many fields; since none of our lower bounds depends on $\mathcal F$, they apply to such oracles as well. The oracles of Aaronson and Wigderson also contain Boolean functions on inputs of every other length, with their extensions. In a lower bound these may be fixed independently of $A$, and queries to them are then unitaries that do not depend on $A$.

(iii) The lower bounds of Theorems~\ref{thm:search} and~\ref{thm:degree} hold verbatim for every query operator of the form $\sum_{\FF\in\mathcal F}\sum_{y\in\FF^n}\ket{\FF,y}\bra{\FF,y}\otimes V_{\FF,y,\tilde A_{\FF}(y)}$, where $\ket{\FF,y}$ is a basis vector of the point register, which holds the field and the point of the query, and the unitaries $V_{\FF,y,a}$ act on the remaining registers and do not depend on the oracle. Examples are phase queries, queries that add an encoding of the answer bitwise modulo two to a register, and controlled queries. The proofs use only that such an operator is an affine function of the indicators $[\tilde A_{\FF}(y)=a]$; see Lemma~\ref{lem:amplitudes}.

(iv) If $c'\ge c$, every extension oracle with cap $c$ has cap $c'$, so $\tilde Q_{\mathcal F,c'}(f)\ge\tilde Q_{\mathcal F,c}(f)$. Our lower bounds are proved with oracles of cap two and therefore hold for every cap $c\ge2$.

(v) Aaronson and Wigderson define the randomized measures through the expected number of queries, and note that the worst-case number gives about the same values \cite{AaronsonWigderson2008eccc}. We count queries in the worst case; Remark~\ref{rem:expected} shows that for search the expected number changes the lower bound by a constant factor only.
\end{remark}

\begin{remark}[Intermediate measurements]\label{rem:deferral}
A finite adaptive circuit may measure between queries and choose its later operations, including whether to query at all, according to the outcomes. If it makes at most $T$ queries on every branch, it can be converted into a $T$-query algorithm in the sense of Definition~\ref{def:algorithm} with the same output distribution for every oracle. Each measurement is replaced by a unitary that copies the outcome into a fresh workspace register, and every operation chosen according to earlier outcomes becomes an operation controlled by these registers. The operations of each branch are arranged so that its $t$-th query is the $t$-th application of the oracle. At the $t$-th application, a branch that makes fewer than $t$ queries first moves the contents of the query register to fresh workspace registers and loads the query register with $\ket{\FF,y}\otimes\lvert\FF\rvert^{-1/2}\sum_{u\in\FF}\ket u$ for a fixed $\FF\in\mathcal F$ and $y\in\FF^n$; this uniform superposition is fixed by every translation $X_h$, so the query acts trivially on it, and the contents are moved back afterwards.
\end{remark}

\subsection{Approximate degree}\label{sec:degree}

Every function $\{0,1\}^N\to\mathbb R$ is represented by a unique real multilinear polynomial in the $N$ entries $A(z)$, and the degree of the function is the degree of this polynomial. The following definition fixes the normalization of approximate degrees used in Theorem~\ref{thm:degree}.

\begin{definition}[Approximate degrees]\label{def:approxdeg}
Let $f$ be a partial Boolean function on $\{0,1\}^N$ and let $0\le\varepsilon<1/2$. Let $\deg_\varepsilon(f)$ be the least degree of a real polynomial $q$ in the entries of $A$ with $\lvert q(A)-f(A)\rvert\le\varepsilon$ for every $A\in\dom(f)$; no constraint is imposed outside $\dom(f)$. The \emph{bounded approximate degree} $\bdeg_\varepsilon(f)$ is the least degree of such a polynomial $q$ that also satisfies $0\le q(A)\le1$ for every $A\in\{0,1\}^N$.
\end{definition}

Both minima exist: the multilinear polynomial that equals $f$ on $\dom(f)$ and $0$ elsewhere qualifies for both. By definition, $\bdeg_\varepsilon(f)\ge\deg_\varepsilon(f)$, and for total $f$ the number $\deg_\varepsilon(f)$ is the usual $\varepsilon$-approximate degree.

Beals et al.~\cite{BealsBCMW2001} bound the degree of the acceptance probability in the standard query model. Since this probability lies in $[0,1]$ on all Boolean inputs, $Q(f)\ge\frac12\bdeg_{1/3}(f)$, as stated for partial functions by Ben-David et al.~\cite{BBGK2018}. In our notation Theorem~\ref{thm:degree} gives the corresponding bound for extension oracles. For every nonempty finite set $\mathcal F$ of finite fields, every $c\ge2$ and every partial Boolean function $f$,
\[
 \tilde Q_{\mathcal F,c}(f)\ \ge\ \tfrac12\bdeg_{1/3}(f)\ \ge\ \tfrac12\deg_{1/3}(f).
\]

The two degrees can differ exponentially in $n$. On tables with exactly one mark, the linear polynomial $\sum_{z:z_1=1}A(z)$ gives its first bit. No constant approximates both answers, so $\deg_{1/3}(\mathrm{FIRSTBIT}_n)=1$. Boundedness raises the degree to at least $\sqrt{N/14}$ by Lemma~\ref{lem:firstbit}.

\subsection{Outline of the proofs}\label{sec:outline}

Our starting point is a random multiquadratic extension chosen independently in each field and held fixed throughout the computation. By locality, the joint law of the answers at $k$ points depends on at most $k$ entries of the table (Section~\ref{sec:locality}). We use this observation twice.

\emph{From acceptance probabilities to search.} Expanding the acceptance probability after $T$ queries gives products of at most $2T$ answer indicators. By locality the average of each product depends on at most $2T$ bits, hence has degree at most $2T$ (Section~\ref{sec:polynomial}). This proves Theorem~\ref{thm:degree}. In Section~\ref{sec:search} we average separately over tables whose marks all lie in one half of the cube, according to the first bit. Combining the two averages gives a polynomial in the number of marks that starts at $1/2$ and reaches at least $2/3$ at one mark. A derivative bound gives the degree needed for Theorem~\ref{thm:search}. The same argument bounds the average success for a random mark. We then control correlations between lengths and select one computable oracle pair for all machines (Theorem~\ref{thm:separation}).

\emph{From phases to simulation.} Section~\ref{sec:simulation} stores the random choice coherently in an additional register. After a change of basis and a choice of phases on this register, locality bounds the number of table entries needed for each transition at step $t$ by $2t$. Reading those bits and erasing them costs $4t$ standard queries, giving Theorem~\ref{thm:sim}. Section~\ref{sec:stepcost} gives an algorithm whose intermediate states force a quadratic cost for every choice of phases arising from shortest query sequences, when only this register and the algorithm's registers persist between steps.

\section{Uniform extensions and locality}\label{sec:locality}

Fix a nonempty finite set $\mathcal F$ of finite fields. For each field, independently choose a uniform multiquadratic extension of $A$ and keep it fixed throughout the computation. For $c\ge2$, a guarantee for every extension with cap $c$ also holds on average under this choice. We show that the joint law of the answers at $k$ fixed points depends on at most $k$ table entries, whose addresses depend only on the points.

The first lemma describes the multiquadratic extensions of $A$ over one field.

\begin{lemma}[Structure]\label{lem:structure}
Let $\FF$ be a finite field and $A\colon\{0,1\}^n\to\{0,1\}$.
\begin{itemize}
\item[(a)] For $z,z'\in\{0,1\}^n$, $\delta_z(z')=[z=z']$. The polynomials $\delta_z$, $z\in\{0,1\}^n$, form a basis of the space of multilinear polynomials over $\FF$, and the restriction map $\mathcal Q_{\FF}\to\FF^{\{0,1\}^n}$, $g\mapsto(g(z))_{z\in\{0,1\}^n}$, is onto.
\item[(b)] $\dim K_{\FF}=3^n-2^n$, and the multiquadratic polynomials $g$ with $g(z)=A(z)$ for all $z\in\{0,1\}^n$ form the coset $L_{\FF} A+K_{\FF}$, which has $\lvert\FF\rvert^{3^n-2^n}$ elements.
\item[(c)] If $\lvert\FF\rvert\ge3$, distinct elements of $\mathcal Q_{\FF}$ induce distinct functions $\FF^n\to\FF$.
\item[(d)] If $\lvert\FF\rvert=2$, then $\FF^n=\{0,1\}^n$, and every element of $L_{\FF} A+K_{\FF}$ induces the function $A$.
\end{itemize}
\end{lemma}

\begin{proof}
On a grid $S^n$ with $S\subseteq\FF$ of size $d+1$, the products of the univariate Lagrange polynomials
\[
\prod_{i=1}^n\ \prod_{s\in S\setminus\{z_i\}}\frac{x_i-s}{z_i-s}\qquad(z\in S^n)
\]
restrict to the coordinate vectors. Their number $(d+1)^n$ is the dimension of the space of polynomials of multidegree at most $d$, so restriction to the grid is an isomorphism on that space.

For $S=\{0,1\}$ these products are $\delta_z$, proving (a). The fiber through $L_{\FF} A$ is its translate of $K_{\FF}$, whose dimension is $3^n-2^n$ by rank--nullity. It therefore contains $\lvert\FF\rvert^{3^n-2^n}$ elements, proving (b). Any three distinct field elements give the grid for (c). In (d) the Boolean cube is already the entire domain.
\end{proof}

The proof of (a) shows in particular that a multilinear polynomial agreeing with $A$ on the cube equals $L_{\FF} A$.

\begin{definition}[Uniformly random multiquadratic extension]\label{def:distribution}
For $A\colon\{0,1\}^n\to\{0,1\}$, let $\mathcal D_A$ be the distribution of the extension oracle $\tilde A=(\tilde A_{\FF})_{\FF\in\mathcal F}$ obtained as follows: for each $\FF\in\mathcal F$, independently, choose $g_{\FF}$ uniformly at random in $L_{\FF} A+K_{\FF}$, and let $\tilde A_{\FF}$ be the function induced by $g_{\FF}$. Equivalently, $\tilde A$ is induced by $LA+\kappa$ with $\kappa$ uniformly distributed in $K$.
\end{definition}

Every oracle in the support of $\mathcal D_A$ is an extension oracle of $A$ with cap $2$, and hence with cap $c$ for every $c\ge2$. Lemma~\ref{lem:structure} describes $\mathcal D_A$ field by field. Formal multiquadratic polynomials and the functions they induce correspond bijectively exactly when the field has at least three elements: if $\lvert\FF\rvert\ge3$, then $\tilde A_{\FF}$ is uniformly distributed over all extensions of $A$ over $\FF$ with cap $2$, by part~(c); over the field with two elements every point is Boolean, and $\tilde A_{\FF}=A$ for every element of the support, by part~(d), although $K_{\FF}\neq\{0\}$. For $A=\mathbf 1_w$ and $\mathcal F=\{\FF\}$, $\mathcal D_A$ is the distribution of the function induced by a polynomial drawn from the distribution $D_w$ of Aaronson and Wigderson \cite{AaronsonWigderson2008eccc}, the uniform distribution over multiquadratic polynomials that equal $1$ at $w$ and $0$ at the other Boolean points; for several fields it arises in the same way from their distributions $D_{w,\FF}$, one for each field of $\mathcal F$, the polynomials over different fields being chosen independently.

The following example shows the distribution in the smallest field in which non-Boolean points exist.

\begin{example}[The field with three elements]\label{ex:three}
Let $\FF$ be the field with three elements. By Lemma~\ref{lem:structure}(c) the map from $\mathcal Q_{\FF}$ to the space of functions $\FF^n\to\FF$ is injective, and both spaces have dimension $3^n$, so every function $\FF^n\to\FF$ is induced by a unique multiquadratic polynomial. Hence the extensions of $A$ over $\FF$ with cap $2$ are exactly the functions $\FF^n\to\FF$ that agree with $A$ on $\{0,1\}^n$, and under $\mathcal D_A$ the values of $\tilde A_{\FF}$ at the $3^n-2^n$ non-Boolean points are independent, uniformly distributed, and independent of $A$.
\end{example}

The field of order three is exceptional. For $n=1$ over $\mathbb F_4$, a polynomial $g$ of degree at most two satisfies $\sum_{u\in\mathbb F_4}g(u)=0$, since the sums of the zeroth, first and second powers vanish. The two off-cube values therefore determine $A(0)\oplus A(1)$. Over a field of order at least five, three distinct off-cube values determine $g$ by interpolation. We next bound how many Boolean entries can influence a given family of answers.

The locality of $\mathcal D_A$ is expressed through good and bad Boolean points, defined as in \cite{AaronsonWigderson2008eccc}. A \emph{queried family} is a family $Y=(Y_{\FF})_{\FF\in\mathcal F}$ of finite sets $Y_{\FF}\subseteq\FF^n$, and its size is $\lvert Y\rvert\coloneqq\sum_{\FF\in\mathcal F}\lvert Y_{\FF}\rvert$.

\begin{definition}[Good and bad points]\label{def:goodbad}
Let $Y$ be a queried family. A Boolean point $z$ is \emph{good} for $Y$ if for every $\FF\in\mathcal F$ there is a polynomial $g\in\mathcal Q_{\FF}$ with
\begin{itemize}
\item[(i)] $g(y)=0$ for all $y\in Y_{\FF}$,
\item[(ii)] $g(z)=1$, and
\item[(iii)] $g(z')=0$ for all Boolean $z'\neq z$.
\end{itemize}
The set of good points is $G(Y)$, and $B(Y)\coloneqq\{0,1\}^n\setminus G(Y)$ is the set of \emph{bad} points. For every good $z$ and every $\FF\in\mathcal F$ we fix one such polynomial $u_{\FF,z}$, the \emph{toggle polynomial}.
\end{definition}

Conditions (ii) and (iii) say that $u_{\FF,z}-\delta_z\in K_{\FF}$. Adding $u_{\FF,z}$ to an extension therefore changes its value at $z$ by $1$ and leaves its values at the other Boolean points unchanged; by condition (i), it also leaves its values at the points of $Y_{\FF}$ unchanged. The next lemma bounds the number of bad points; its proof is the argument of Aaronson and Wigderson \cite{AaronsonWigderson2008eccc}, which we repeat in the form needed here.

\begin{lemma}[Counting]\label{lem:counting}
For every queried family $Y$, $\lvert B(Y)\rvert\le\lvert Y\rvert$. Moreover, every Boolean point that belongs to $Y_{\FF}$ for some $\FF\in\mathcal F$ is bad.
\end{lemma}

\begin{proof}
For a fixed $\FF$, let $V$ be the space of multilinear polynomials vanishing on $Y_{\FF}$. If $h\in V$ has $h(z)\ne0$, then $\delta_z h/h(z)$ is multiquadratic and meets (i)--(iii). The exceptional indices $E_{\FF}$, where evaluation at $z$ vanishes on all of $V$, number at most $\operatorname{codim} V\le\lvert Y_{\FF}\rvert$. Indeed, the Boolean evaluations are linearly independent on the space of multilinear polynomials by Lemma~\ref{lem:structure}(a), and those indexed by $E_{\FF}$ factor through the quotient by $V$.

Thus $B(Y)\subseteq\bigcup_{\FF\in\mathcal F}E_{\FF}$ and $\lvert B(Y)\rvert\le\sum_{\FF}\lvert E_{\FF}\rvert\le\lvert Y\rvert$. For a queried Boolean point, (i) and (ii) are incompatible.

\end{proof}

We can now state the locality of $\mathcal D_A$ with its quantifiers. The bad set is fixed by the queried family before $A$ is chosen, and any two functions that agree on it produce answers with the same joint law.

\begin{lemma}[Locality]\label{lem:locality}
Let $Y$ be a queried family. The set $B(Y)\subseteq\{0,1\}^n$ depends only on $Y$, and $\lvert B(Y)\rvert\le\lvert Y\rvert$. For all $A,A'\colon\{0,1\}^n\to\{0,1\}$ with $A(z)=A'(z)$ for every $z\in B(Y)$, the random vector $(\tilde A_{\FF}(y))_{\FF\in\mathcal F,\,y\in Y_{\FF}}$ has the same distribution under $\tilde A\sim\mathcal D_A$ as under $\tilde A\sim\mathcal D_{A'}$. Consequently, the probability under $\mathcal D_A$ of any event that is determined by the values $\tilde A_{\FF}(y)$, $\FF\in\mathcal F$, $y\in Y_{\FF}$, depends only on the restriction of $A$ to $B(Y)$.
\end{lemma}

\begin{proof}
The first two assertions follow from Definition~\ref{def:goodbad} and Lemma~\ref{lem:counting}. Since $A$ and $A'$ agree on $B(Y)$, every point where they differ has a toggle polynomial in each field. For $g\in L_{\FF}A+K_{\FF}$ put
\[
\tau_{\FF}(g)\coloneqq g+\sum_{z\in G(Y)}\bigl(A'(z)-A(z)\bigr)\,u_{\FF,z},
\]
with the differences read in $\FF$. The added polynomial restricts to $A'-A$ on the cube and to zero on $Y_{\FF}$. Together these translations give a bijection $LA+K\to LA'+K$ preserving all queried values, with inverse obtained by interchanging the tables. It carries one uniform draw to the other, proving equality of the joint laws and hence of all event probabilities.
\end{proof}

For the field $\FF$ with three elements, Lemma~\ref{lem:locality} recovers the conclusion drawn from Example~\ref{ex:three}, that queries outside the cube reveal nothing about $A$. For this $\FF$, with $\mathcal F=\{\FF\}$ and a queried family $Y$, a Boolean point $z\notin Y_{\FF}$ is good, with toggle polynomial the polynomial inducing the indicator function of $z$, so $B(Y)=Y_{\FF}\cap\{0,1\}^n$; hence the answers depend only on the values of $A$ at the queried Boolean points.

Aaronson and Wigderson~\cite{AaronsonWigderson2008eccc} constructed the polynomials $u_{\FF,z}$ and the translation $\tau_{\FF}$ for arbitrary tables. Their translation preserves the answers on $Y_{\FF}$ whenever the two tables agree on $B(Y)$. They used the distributional argument for point functions. In Lemma~\ref{lem:locality} we give the distributional statement for arbitrary tables.

For classical queries, Chen, Chiesa, Gur, O'Connor and Spooner~\cite{ChenCGOS2023} simulated the answers by reading the table at the bad points, as described by Gur, O'Connor and Spooner~\cite{GurOConnorSpooner2024}. Ben Daniel~\cite[Lemma~6.1]{BenDaniel2026} proves the corresponding statement for classical transcripts over several fields with individual degree bounds at least two. At degree two, his visible positions are precisely the points in $B(Y)$.

\section{The polynomial method for extension oracles}\label{sec:polynomial}

For a classical algorithm with fixed random choices, a transcript of $T$ queries specifies answers at no more than $T$ points. By Lemma~\ref{lem:locality}, its probability under $\mathcal D_A$ depends on at most $T$ entries of $A$.

A query in superposition need not select a single address. The probability of an outcome may involve interference between different sequences of addresses. To apply Lemma~\ref{lem:locality}, we first expand that probability.

We apply the polynomial method of Beals et al.~\cite{BealsBCMW2001} to express each amplitude as a linear combination of products of at most $T$ indicators $[\tilde A_{\FF}(y)=a]$ (Lemma~\ref{lem:amplitudes}). Squaring produces products of at most $2T$ indicators, each specifying answers at fixed points. We can now apply locality to each product separately. The resulting average acceptance probability has degree at most $2T$ and lies in $[0,1]$ on the whole cube (Theorem~\ref{thm:averaged}).

We first fix the language of monomials. An \emph{indicator monomial} of length $r\ge0$ is a finite sequence $\mu=((\FF_1,y_1,a_1),\dots,(\FF_r,y_r,a_r))$ with $\FF_i\in\mathcal F$, $y_i\in\FF_i^n$ and $a_i\in\FF_i$. Its value at a family $g=(g_{\FF})_{\FF\in\mathcal F}$ of functions $g_{\FF}\colon\FF^n\to\FF$ is
\[
\mu(g)\coloneqq\prod_{i=1}^r\,[\,g_{\FF_i}(y_i)=a_i\,]\in\{0,1\},
\]
and the empty monomial has the value $1$. The concatenation $\mu\mu'$ of two monomials is a monomial whose length is the sum of their lengths, and $(\mu\mu')(g)=\mu(g)\mu'(g)$. The \emph{queried family} of $\mu$ is $Y(\mu)\coloneqq(Y_{\FF}(\mu))_{\FF\in\mathcal F}$ with $Y_{\FF}(\mu)\coloneqq\{y_i : \FF_i=\FF\}$; thus $\lvert Y(\mu)\rvert\le r$, and $\mu(g)$ depends only on the values of $g$ at the points of $Y(\mu)$.

For a $T$-query algorithm $\mathcal A$ over $\mathcal F$ as in Definition~\ref{def:algorithm}, a family $g$ and $0\le t\le T$, let
\[
\ket{\mathcal A_t(g)}\coloneqq U_t\,O_g\,U_{t-1}\cdots U_1\,O_g\,U_0\ket0
\]
be the state after $t$ queries and the unitary $U_t$; thus $\ket{\mathcal A_T(g)}=\ket{\mathcal A(g)}$. The next lemma is the argument of Beals et al.\ \cite{BealsBCMW2001} in the form for oracles with non-Boolean answers given by Aaronson \cite{Aaronson2002collision}.

\begin{lemma}[Amplitudes]\label{lem:amplitudes}
Let $\mathcal A$ be a $T$-query algorithm over $\mathcal F$. For each $t\in\{0,\dots,T\}$ there are finitely many indicator monomials $\mu$, each of length at most $t$, and vectors $\ket{\alpha_{t,\mu}}\in\mathcal H$ that do not depend on $g$, such that
\[
\ket{\mathcal A_t(g)}=\sum_\mu\mu(g)\,\ket{\alpha_{t,\mu}}\qquad\text{for every family }g .
\]
Consequently, for every orthogonal projector $\Pi$ on $\mathcal H$ there are finitely many pairs $(\mu,\mu')$ of indicator monomials of length at most $T$ and complex numbers $\zeta_{\mu,\mu'}$ such that
\begin{equation}\label{eq:acceptance}
\lVert\Pi\ket{\mathcal A(g)}\rVert^2=\sum_{(\mu,\mu')}\zeta_{\mu,\mu'}\,(\mu\mu')(g)\qquad\text{for every family }g .
\end{equation}
\end{lemma}

\begin{proof}
In each point block exactly one answer indicator is one, so
\[
 O_g=\sum_{\FF,y,a}[g_{\FF}(y)=a]\,
       \bigl(\ket{\FF,y}\bra{\FF,y}\otimes X_a\bigr)\otimes I_{\mathrm{work}},
\]
with each term zero outside its block. Expand the product defining $\ket{\mathcal A_t(g)}$ using this sum at each of the $t$ oracle factors. Each term picks one indicator per factor, leaving a vector independent of $g$. Grouping terms gives the claimed expansion, with just $U_0\ket0$ for the empty monomial at $t=0$. Since the indicators are real and $\Pi^\dagger\Pi=\Pi$, squaring the projected norm gives \eqref{eq:acceptance} with
$\zeta_{\mu,\mu'}=\langle\alpha_{T,\mu}\vert\Pi\vert\alpha_{T,\mu'}\rangle$.
\end{proof}

The proof uses only that each query operator is an affine function of the indicators $[g_{\FF}(y)=a]$, that is, a fixed operator plus a linear combination of these indicators, with operator coefficients independent of the oracle; the term with the fixed operator appends nothing to a monomial. The operators of Remark~\ref{rem:model}(iii) have this form, $\sum_{\FF,y,a}[g_{\FF}(y)=a]\,\ket{\FF,y}\bra{\FF,y}\otimes V_{\FF,y,a}$, so Lemma~\ref{lem:amplitudes} and Theorem~\ref{thm:averaged} hold for them as well, and with them Theorem~\ref{thm:degree} and the lower bound in Theorem~\ref{thm:search}.

Zhandry~\cite{Zhandry2013eccc,Zhandry2012ibe} showed that the output probabilities of a $T$-query quantum algorithm with a random oracle are linear combinations of joint probabilities for at most $2T$ oracle values. Meyer and Pommersheim~\cite{MeyerPommersheim2011} obtained a related result for learning problems. We combine this observation with Lemma~\ref{lem:locality} to bound the degree of the average in~\eqref{eq:acceptance} as a polynomial in the table entries.

\begin{theorem}[Averaged acceptance probability]\label{thm:averaged}
Let $\mathcal A$ be a $T$-query algorithm over $\mathcal F$, let $\Pi$ be an orthogonal projector on $\mathcal H$, and for $A\in\{0,1\}^N$ put
\[
P(A)\coloneqq\mathbb E_{\tilde A\sim\mathcal D_A}\,\lVert\Pi\ket{\mathcal A(\tilde A)}\rVert^2 .
\]
Then the function $P$ on $\{0,1\}^N$ is represented by a real multilinear polynomial of degree at most $2T$ in the $N$ entries of $A$, and $0\le P(A)\le1$ for every $A\in\{0,1\}^N$.
\end{theorem}

\begin{proof}
For each term of \eqref{eq:acceptance} put $\nu=\mu\mu'$. Its expected indicator is
\[
H_\nu(A)=\Pr_{\tilde A\sim\mathcal D_A}\bigl[\nu(\tilde A)=1\bigr].
\]
By Lemma~\ref{lem:locality}, $H_\nu$ depends only on the bits in $B(Y(\nu))$. There are at most $\lvert Y(\nu)\rvert\le2T$ such bits, so multilinear interpolation on them gives a real polynomial of degree at most $2T$ (Section~\ref{sec:degree}). For an empty set of bits this polynomial is constant. Averaging \eqref{eq:acceptance} and taking real parts gives
\[
P(A)=\sum_{\mu,\mu'}\operatorname{Re}(\zeta_{\mu,\mu'})\,H_{\mu\mu'}(A).
\]
The sets of bits may differ across terms, but the sum still has degree at most $2T$. As an average of probabilities, $P$ lies in $[0,1]$ on the whole cube.
\end{proof}

\begin{proof}[Proof of Theorem~\ref{thm:degree}]
For a $T$-query algorithm computing $f$ with cap $c\ge2$, take $\Pi=\Pi_1$ in Theorem~\ref{thm:averaged}, using the zero projector if $1$ is absent. For $A\in\dom(f)$ each oracle in the average has cap $2\le c$. The probability of output $1$ thus differs from $f(A)$ by at most the error probability, at most $1/3$. The same holds after averaging. Since $P$ is bounded on the whole cube and has degree at most $2T$, we obtain $\deg_{1/3}(f)\le\bdeg_{1/3}(f)\le2T$.
\end{proof}

The proof uses only that $\mathcal A$ succeeds on average over $\mathcal D_A$ for every $A\in\dom(f)$.

Over the field with three elements, the conclusion of Theorem~\ref{thm:averaged} can be seen without Lemma~\ref{lem:locality}. Let $\FF$ be this field and $\mathcal F=\{\FF\}$. By Example~\ref{ex:three}, under $\mathcal D_A$ the values of $\tilde A_{\FF}$ outside the cube are independent of $A$; fix them. Then an indicator $[\tilde A_{\FF}(y)=a]$ with $y$ outside the cube is a constant, and one with $y=z$ Boolean is $A(z)$, $1-A(z)$ or $0$. So, with $g=\tilde A$, the right-hand side of \eqref{eq:acceptance} is a polynomial of degree at most $2T$ in the entries of $A$ for each fixed choice of the values outside the cube, and so is its average over these values, which is $P(A)$.

Over a larger field, the answers at several points outside the cube can depend on $A$, and this shortcut is not available; Lemma~\ref{lem:locality} replaces it. The average over $\mathcal D_A$ matters as well. If each $A$ is given one fixed extension whose values outside the cube depend on $A$, such as the multilinear extension, the acceptance probability need not be a polynomial of low degree. The example of the Introduction, in the general form of Proposition~\ref{prop:multilinear} and run against the multilinear extension, shows this.

\begin{remark}[Averaging is essential, and cap $1$ fails]\label{rem:fixed}
Theorem~\ref{thm:averaged} does not hold for a fixed extension. Let $\FF$ be a field with at least three elements, let $\mathcal F=\{\FF\}$, let $n\ge6$, and consider the one-query algorithm of Proposition~\ref{prop:multilinear} for the first bit, run with the multilinear extension oracle $LA$. Its acceptance probability $q(A)$ is $0$ or $1$ for every $A\in\{0,1\}^N$, and $q(\mathbf 1_w)=w_1$ for every $w$. Like every function on $\{0,1\}^N$, the function $q$ is represented by a real multilinear polynomial, and by Lemma~\ref{lem:firstbit} below the degree of this polynomial is at least $\sqrt{N/14}\ge\sqrt{64/14}>2$, whereas a statement like Theorem~\ref{thm:averaged} for this fixed oracle would give degree at most $2$. The same example shows that the cap $c\ge2$ in Theorem~\ref{thm:degree} cannot be lowered to $1$ when $\mathcal F$ contains a field with at least three elements: then $\tilde Q_{\mathcal F,1}(\mathrm{FIRSTBIT}_n)=1$, while $\bdeg_{1/3}(\mathrm{FIRSTBIT}_n)\ge\sqrt{N/14}$, again by Lemma~\ref{lem:firstbit}, and $\tfrac12\sqrt{N/14}>1$ because $n\ge6$.
\end{remark}

\section{Search}\label{sec:search}

The averaged acceptance polynomial has degree at most $2T$ and is bounded on the whole cube. On tables with a single mark it must distinguish the two possible first bits. We now use boundedness away from these tables to force a large degree.

\subsection{The lower bound}\label{sec:lowerbound}

The degree bound for the first-bit problem, Lemma~\ref{lem:firstbit} below, uses two classical tools. The first reduces a multivariate polynomial to a univariate one by averaging over the points of equal Hamming weight; we reproduce the short proof of Beals et al.~\cite{BealsBCMW2001}, who credit the symmetrization to Minsky and Papert. For a real variable $s$ and an integer $k\ge0$ we write $\binom sk\coloneqq s(s-1)\cdots(s-k+1)/k!$, a polynomial of degree $k$ in $s$.

\begin{lemma}[Symmetrization]\label{lem:symmetrization}
Let $Z\subseteq\{0,1\}^n$ have $M\ge1$ elements, and let $q$ be a real multilinear polynomial of degree at most $d$ in the variables $A(z)$, $z\in Z$. Then there is a real polynomial $p$ in one variable $s$, of degree at most $d$, such that for every integer $j$ with $0\le j\le M$, $p(j)$ is the average of $q$ over the $\binom Mj$ points of $\{0,1\}^Z$ with exactly $j$ coordinates equal to $1$.
\end{lemma}

\begin{proof}
For a monomial $\prod_{z\in R}A(z)$, put $r\coloneqq|R|$. At weight $j$ exactly $\binom jr$ of the $\binom Mr$ monomials indexed by $r$-subsets are $1$. By symmetry each has average $\binom jr/\binom Mr$, including when $j<r$. Replacing each monomial in $q$ by $\binom sr/\binom Mr$ gives $p$.

\end{proof}

The second tool bounds the degree of a polynomial that is bounded at the integer points of an interval and has a large derivative somewhere in it. It is due to Ehlich and Zeller \cite{EhlichZeller1964} and to Rivlin and Cheney \cite{RivlinCheney1966}; we use it, without proof, in the form stated by Beals et al.\ \cite{BealsBCMW2001}.

\begin{lemma}[{\cite{BealsBCMW2001}}]\label{lem:ezrc}
Let $M\ge1$ be an integer, let $b_1\le b_2$ be real numbers, and let $p$ be a real polynomial in one variable with $b_1\le p(j)\le b_2$ for every integer $j$ with $0\le j\le M$. If $\lvert p'(s_0)\rvert\ge\gamma$ for some real $s_0\in[0,M]$ and some $\gamma>0$, then $\deg(p)\ge\sqrt{\gamma M/(\gamma+b_2-b_1)}$.
\end{lemma}

One symmetrization on each half of the cube will serve both worst-case and average-case search.

\begin{lemma}[First-bit polynomials]\label{lem:firstbit}
Let $q$ be a real polynomial of degree at most $d\ge0$ in the entries of $A$, with $0\le q(A)\le1$ for every $A\in\{0,1\}^N$. For a uniform marked point $w$ put
\[
 s\coloneqq\mathbb E_w\bigl[w_1q(\mathbf 1_w)+(1-w_1)(1-q(\mathbf 1_w))\bigr],
 \qquad \gamma\coloneqq |s-1/2|.
\]
Then $d^2\ge \gamma N/(2(1+\gamma))$. In particular $d^2\ge N/14$ if $q(\mathbf 1_w)\ge2/3$ for $w_1=1$ and $q(\mathbf 1_w)\le1/3$ for $w_1=0$.
\end{lemma}

\begin{proof}
Multilinearize $q$ by replacing each positive power of a variable by the variable itself. This preserves all Boolean values and cannot increase the degree. For $b=0,1$, set all entries outside $Z_b\coloneqq\{z:z_1=b\}$ to zero and apply Lemma~\ref{lem:symmetrization} on $Z_b$, of size $M\coloneqq N/2$. The resulting polynomial $p_b$ has degree at most $d$ and takes values in $[0,1]$ at the integers from $0$ to $M$. Both have $p_b(0)=q(\mathbf 0)$, while $p_b(1)$ is the mean of $q(\mathbf 1_w)$ over $w\in Z_b$. Hence
\[
 p\coloneqq\tfrac12(p_1+1-p_0)
 \quad\text{satisfies}\quad p(0)=\tfrac12,\quad p(1)=s.
\]
It obeys the same degree and range bounds. For $\gamma>0$ the mean value theorem gives $|p'(\xi)|=\gamma$ for some $\xi\in(0,1)$. Lemma~\ref{lem:ezrc} gives $d^2\ge\gamma M/(1+\gamma)$, which also holds for $\gamma=0$. The stated pointwise bounds imply $s\ge2/3$ and hence $\gamma\ge1/6$.

\end{proof}

More precisely, the lower bound in Theorem~\ref{thm:search} is $\sqrt{N/56}$ for either task.

\begin{proof}[Proof of the lower bound in Theorem~\ref{thm:search}]
By Theorem~\ref{thm:degree} and Lemma~\ref{lem:firstbit}, computing the first bit requires at least $\tfrac12\sqrt{N/14}=\sqrt{N/56}$ queries. An algorithm that outputs the marked point also computes its first bit, by grouping the measurement outcomes by first bit and assigning any invalid output to $0$. This preserves the query count and cannot decrease the probability of success.

\end{proof}

\subsection{Algorithms}\label{sec:algorithms}

The upper bound in Theorem~\ref{thm:search} is Grover search with queries at Boolean points, where every extension takes the values of $A$. Our query is additive rather than a sign query, which explains the factor two in odd characteristic.

\begin{proposition}[Grover search at Boolean points]\label{prop:grover}
Let $\FF\in\mathcal F$. For $n\ge2$, Grover search with queries at Boolean points of $\FF^n$ outputs $w$ with probability at least $1-1/N$, for every $w\in\{0,1\}^n$ and every extension oracle of $\mathbf 1_w$ over $\mathcal F$ with any cap; it makes at most $2\lfloor(\pi/4)\sqrt N\rfloor$ queries, and at most $\lfloor(\pi/4)\sqrt N\rfloor$ queries if $\FF$ has characteristic two. For $n=1$, one query at a Boolean point determines $w$ with certainty.
\end{proposition}

\begin{proof}
On Boolean points all extensions return $A(z)=\mathbf 1_w(z)$. For $n=1$ query $0$ and return the complement of the answer.

For $n\ge2$ we implement the sign query $\ket z\mapsto(-1)^{A(z)}\ket z$. In characteristic two, prepare the answer register in $(\ket0-\ket1)/\sqrt2$. Translation by $1$ interchanges $\ket0$ and $\ket1$, so a single query gives the required sign. More generally, for any linear functional $\tau$ over $\mathbb F_2$ with $\tau(1)=1$ (extend $1$ to a basis), the state proportional to $\sum_{u\in\FF}(-1)^{\tau(u)}\ket u$ has eigenvalue $(-1)^{\tau(h)}$ under every $X_h$, by translation of the index.

In odd characteristic, query with answer register $\ket0$, apply $\ket u\mapsto(-1)^{[u=1]}\ket{-u}$ and query again. These steps send the answer register through
\[
 \ket0\ \longmapsto\ \ket{A(z)}\ \longmapsto\
 (-1)^{A(z)}\ket{-A(z)}\ \longmapsto\ (-1)^{A(z)}\ket0 .
\]

Grover search~\cite{Grover1996} starts in the uniform superposition on the cube. Each iteration uses one sign query followed by reflection about this initial state. For $\sin\theta=1/\sqrt N$ with $0<\theta<\pi/2$, Boyer, Brassard, H{\o}yer and Tapp~\cite{BoyerBHT1998} give success at least $1-\sin^2\theta=1-1/N$ after $\lfloor\pi/(4\theta)\rfloor$ iterations. Since $\theta\ge1/\sqrt N$, the query counts follow. For $n=1$ this guarantee would be only $1/2$.
\end{proof}

\begin{proof}[Proof of the upper bound in Theorem~\ref{thm:search}]
Proposition~\ref{prop:grover} gives success at least $3/4$ for $n\ge2$. For $n=1$ it succeeds with certainty in one query, within the same upper bound, and zero queries cannot distinguish the two possible marks.

An algorithm that outputs $w$ also outputs $w_1$, so the upper bound holds for both problems. Together with the lower bound, for $n\ge2$,
\[
\sqrt{N/56}\ \le\ \tilde Q_{\mathcal F,c}(\mathrm{FIRSTBIT}_n)\ \le\ \tilde Q_{\mathcal F,c}(\mathrm{SEARCH}_n)\ \le\ 2\lfloor(\pi/4)\sqrt N\rfloor ,
\]
and for $n=1$ both complexities equal $1$. This proves Theorem~\ref{thm:search}.
\end{proof}

We now show that the cap $c\ge2$ cannot be lowered to $1$ when $\mathcal F$ contains a field with more than two elements. With cap $1$ the only extension of $\mathbf 1_w$ over $\FF$ is $\delta_w$, and a single query at a well-chosen point, non-Boolean when $n\ge2$, reveals any bit of $w$. This is a simple variant of the observation of Juma, Kabanets, Rackoff and Shpilka \cite{JumaKRS2009}, reported in \cite{AaronsonWigderson2008eccc}, that over a field of characteristic other than two the sum $\sum_{z}A(z)$ equals $2^n$ times the value of the multilinear extension at $(1/2,\dots,1/2)$, so that one query gives the number of marked points modulo the characteristic, which decides the OR problem when the characteristic exceeds $2^n$.

\begin{proposition}[Multilinear extensions]\label{prop:multilinear}
Suppose that $\mathcal F$ contains a field $\FF$ with at least three elements, and let $\eta\in\FF\setminus\{0,1\}$. For $i\in\{1,\dots,n\}$ let $y^{(i)}\in\FF^n$ be the point with $y^{(i)}_i=1$ and $y^{(i)}_k=\eta$ for $k\neq i$. Then for every $w\in\{0,1\}^n$ the only extension of $\mathbf 1_w$ over $\FF$ with cap $1$ is the function induced by $\delta_w$, and
\[
\delta_w\bigl(y^{(i)}\bigr)=[w_i=1]\;\eta^{\,\lvert\{k\neq i\,:\,w_k=1\}\rvert}\,(1-\eta)^{\lvert\{k\neq i\,:\,w_k=0\}\rvert},
\]
which is nonzero if and only if $w_i=1$. Consequently, the algorithm that queries $y^{(i)}$ over $\FF$ and outputs $1$ if and only if the answer is nonzero outputs $w_i$ with certainty for every extension oracle of $\mathbf 1_w$ over $\mathcal F$ with cap $1$, and $\tilde Q_{\mathcal F,1}(\mathrm{FIRSTBIT}_n)=1$. Over the field with two elements every point is Boolean, and an extension with any cap is $A$ itself.
\end{proposition}

\begin{proof}
Lemma~\ref{lem:structure}(a) gives uniqueness and the polynomial $L_{\FF}\mathbf 1_w=\delta_w$. Its $i$-th factor at $y^{(i)}$ is $[w_i=1]$, and the rest equal $\eta$ or $1-\eta$, both nonzero. This proves the formula and the one-query upper bound. With no queries the output law is independent of $w$. Over $\mathbb F_2$ the cube is the entire domain.
\end{proof}

Proposition~\ref{prop:multilinear} is the general form of the example in the Introduction, which is the case $n=2$ and $i=1$, with $\FF$ the field with three elements, $\eta=2$ and the query point $y^{(1)}=(1,2)$.

\subsection{Variants of the lower bound}\label{sec:variants}

When the algorithm returns the whole address, one additional Boolean query verifies it. This gives a better constant.

\begin{corollary}[Search with a verification query]\label{cor:verification}
If a $T$-query algorithm over $\mathcal F$ outputs $w$ with probability at least $2/3$ for every $w\in\{0,1\}^n$ and every extension oracle of $\mathbf 1_w$ with cap $c\ge2$, then $T\ge\sqrt{N/10}-1/2$.
\end{corollary}

\begin{proof}
Run the algorithm and query its output at any fixed field, rejecting invalid addresses. This is a $(T+1)$-query test by Remark~\ref{rem:deferral}, padding the invalid branches. For each address $z$, let $P_z$ be the probability of output $z$ averaged over $\tilde A\sim\mathcal D_A$, taking $P_z=0$ for absent outcomes. Since the verifying query reads $A(z)$, the average acceptance probability is
\[
 P'(A)=\sum_{z\in\{0,1\}^n} A(z)P_z(A).
\]
This lies in $[0,1]$ for every Boolean table. Each $P_z$ has degree at most $2T$ by Theorem~\ref{thm:averaged}, so $P'$ has degree at most $2T+1$.

We have $P'(\mathbf 0)=0$ and $P'(\mathbf 1_w)\ge2/3$ for every $w$. Multilinearizing and symmetrizing over all $N$ entries by Lemma~\ref{lem:symmetrization} gives $p$ of degree at most $2T+1$, bounded between $0$ and $1$ at the integers $0,\dots,N$, with $p(1)-p(0)\ge2/3$. The mean value theorem and Lemma~\ref{lem:ezrc} give
\[
 (2T+1)^2\ge \frac{(2/3)N}{1+2/3}=\frac{2N}{5}.
\]
Thus $T\ge\sqrt{N/10}-1/2$.
\end{proof}

The same proof gives a bound for deciding whether a mark exists, even under the promise of at most one mark. With error at most $1/3$, the decision algorithm itself has $p(1)-p(0)\ge1/3$. Taking $\gamma=1/3$ and using $\deg p\le2T$ gives $4T^2\ge N/4$, or $T\ge\sqrt N/4$.

The expected number of queries, the convention of Aaronson and Wigderson \cite{AaronsonWigderson2008eccc} for randomized algorithms, changes the lower bound by a constant factor only.

\begin{remark}[Expected number of queries]\label{rem:expected}
Consider an algorithm that measures between queries and decides, according to the outcomes, whether to make a further query or to stop, and let the random variable $\mathbf T$ be its number of queries. Suppose that for every $w$ and every extension oracle of $\mathbf 1_w$ with cap $c\ge2$ it outputs $w_1$ with probability at least $2/3$ and $\mathbb E[\mathbf T]\le\bar T$. Then $12\bar T\ge\sqrt{N/104}$.

Stop before query $T'+1$, where $T'\coloneqq\lfloor12\bar T\rfloor$, and answer $0$ on truncation. By Markov's inequality the loss on any promised oracle is at most $\bar T/(T'+1)<1/12$. Thus success still exceeds $7/12$. Even if private computation is unbounded, a common finite time cutoff preserves this strict inequality: for each of the finitely many promised oracles the probability of a correct output by time $t$ increases to the eventual success probability. Return $0$ at the cutoff and on invalid outputs. The resulting finite circuit makes at most $T'$ queries on every branch, including off the promise. By Remark~\ref{rem:deferral} and Theorem~\ref{thm:averaged}, its average probability of output $1$ has degree at most $2T'$. Lemma~\ref{lem:firstbit} with $\gamma>1/12$ gives $(2T')^2\ge(1/12)(N/2)/(13/12)=N/26$, proving the bound.
\end{remark}

\subsection{From one length to a fixed oracle}\label{sec:oracle}

Theorem~\ref{thm:search} gives hard instances separately at each length. To prove Theorem~\ref{thm:separation} we need one computable oracle pair that works at all lengths against all polynomial-time quantum machines.

\emph{Ordinary oracles.} Bennett, Bernstein, Brassard and Vazirani~\cite{BennettBBV1997} separated $\mathrm{NP}\cap\mathrm{coNP}$ from quantum time $o(2^{n/3})$ almost surely relative to a random permutation, extending a classical result of Bennett and Gill~\cite{BennettGill1981}. Hitchcock, Sekoni and Shafei~\cite{HitchcockSS2025} separate $\mathrm{NP}\cap\mathrm{coNP}$ from $\mathrm{BQP}$ relative to every quasipolynomial-space random permutation. They note that the separation also holds for $\mathrm{UP}\cap\mathrm{coUP}$. Fortnow and Rogers~\cite{FortnowRogers1999} constructed an oracle relative to which $\mathrm P=\mathrm{BPP}=\mathrm{BQP}\ne\mathrm{UP}\cap\mathrm{coUP}$. With one uniform mark per length, Menda and Watrous~\cite{MendaWatrous2018} used the first bit to separate $\mathrm{UP}\cap\mathrm{coUP}$ from quantum statistical zero knowledge almost surely.

\emph{Algebraic oracles.} Aaronson and Wigderson~\cite{AaronsonWigderson2008eccc} used random marks and random extensions to separate $\mathrm{NP}^A$ from $\mathrm{BPP}^{\tilde A}$. Using Razborov's quantum communication lower bound for Disjointness~\cite{Razborov2003}, they obtained $\mathrm{NP}^A\not\subseteq\mathrm{BQP}^{\tilde A}$ with multilinear extensions. They reported that they knew no proof of the latter separation by direct construction of polynomials. Our direct construction for $\mathrm{UP}^A\cap\mathrm{coUP}^A$ uses multiquadratic extensions. For our language, a multilinear extension over any field of size at least three would expose the first bit in one query.

The next lemma is a form of the lower bound of Theorem~\ref{thm:search} with a uniformly random marked point and with success measured on average over the point and over the random extension; $\mathcal F$, $n$, $N=2^n$ and $\mathcal D_A$ are as before.

\begin{lemma}[Average case]\label{lem:average}
Let $\mathcal A$ be a $T$-query algorithm over $\mathcal F$ with $\mathrm{Out}=\{0,1\}$. Let $w$ be uniformly distributed in $\{0,1\}^n$ and, given $w$, let $\tilde A\sim\mathcal D_{\mathbf 1_w}$. Then
\[
\Bigl\lvert\Pr\bigl[\mathcal A^{\tilde A}=w_1\bigr]-\tfrac12\Bigr\rvert\ \le\ \frac{12\,T^2}{N}.
\]
\end{lemma}

\begin{proof}
Take $q$ to be the probability of output $1$ averaged over the extension. By Theorem~\ref{thm:averaged} it satisfies the hypotheses of Lemma~\ref{lem:firstbit} with $d=2T$. Since the only outputs are $0$ and $1$, the quantity $s$ there is precisely the success probability in the present lemma. Thus, since $\gamma\le1/2$,
\[
 4T^2\ge\frac{\gamma N}{2(1+\gamma)}\ge\frac{\gamma N}{3},
\]
which gives the claim. If $s\ge2/3$, the first inequality gives $4T^2\ge N/14$, so $T\ge\sqrt{N/56}$ also for average success.

\end{proof}

The proof uses $\mathcal A$ only through Theorem~\ref{thm:averaged}. By the paragraph after the proof of Lemma~\ref{lem:amplitudes}, Lemma~\ref{lem:average} therefore holds for every algorithm that alternates unitaries that do not depend on the oracle with $T$ query operators, where each query operator is an affine function of the indicators $[\tilde A_{\FF}(y)=a]$ with operator coefficients that depend neither on $w$ nor on $\tilde A$, and is unitary for every family of functions $\tilde A_{\FF}\colon\FF^n\to\FF$. This form is needed in the proof of Theorem~\ref{thm:oracle}, where a single query may address several lengths in superposition.

For all lengths at once, a \emph{Boolean oracle} is a family $A=(A_n)_{n\ge1}$ of functions $A_n\colon\{0,1\}^n\to\{0,1\}$, and an \emph{extension of $A$ with cap two} is a family $\tilde A=(\tilde A_{n,\FF})$, indexed by the lengths $n\ge1$ and the finite fields $\FF$, in which $\tilde A_{n,\FF}$ is an extension of $A_n$ over $\FF$ with cap two in the sense of Definition~\ref{def:extension}. These are the oracles and extensions of Aaronson and Wigderson \cite{AaronsonWigderson2008eccc} with degree at most two in each variable. Isomorphic fields are identified as in Section~\ref{sec:polys}, and a presentation of the field of each order, computable uniformly in the order, is fixed, with the order in binary, field elements encoded by strings of a common length $O(\log|\FF|)$, and points by concatenations of these strings. Use a self-delimiting encoding of the length and field order with zero padding after the data, so that valid addresses in each register are decidable.

In this subsection a \emph{machine} is a deterministic Turing machine that, on input $x$, writes in time polynomial in $\lvert x\rvert$ a quantum circuit of oracle gates and of gates from a fixed finite universal set with algebraic entries, which we take to contain the NOT and Toffoli gates; the circuit is applied to the all-zero state, its first qubit is measured, and the outcome is the output. Oracle gates map $\ket{n,\FF,y,u}$, where $y\in\FF^n$ and $u\in\FF$, to $\ket{n,\FF,y,u+\tilde A_{n,\FF}(y)}$, which is the query \eqref{eq:query} with the length as a further part of the address, and fix every basis state that encodes no such quadruple; so a machine may query in superposition over lengths, fields and points. Oracle gates count as one query each. On inputs of length $n$ a machine applies polynomially many of them, and their registers can hold only finitely many lengths and fields. The gates allow every field that fits in the query register. This includes fields with $\log|\FF|=O(m)$ at oracle length $m$, as in the restricted convention of Aaronson and Wigderson~\cite{AaronsonWigderson2008eccc}. The class $\mathrm{BQP}^{\tilde A}$ consists of the languages for which some machine outputs the correct membership bit with probability at least $2/3$ on every input, and $\mathrm{BQP}$ is the same class for machines without oracle gates. $\mathrm{UP}^A$ consists of the languages accepted by a polynomial-time nondeterministic Turing machine with oracle $A$ that has at most one accepting computation on every input, and $\mathrm{coUP}^A$ of their complements.

The \emph{random oracle} is a random Boolean oracle with a random extension: the points $w^{(n)}\in\{0,1\}^n$, $n\ge1$, are independent and uniformly distributed, $A_n\coloneqq\mathbf 1_{w^{(n)}}$, and, given the points, the functions $\tilde A_{n,\FF}$ are independent over all pairs $(n,\FF)$, and $\tilde A_{n,\FF}$ is induced by a uniformly random element of $L_{\FF}A_n+K_{\FF}$, with $K_{\FF}$ the kernel for the length $n$. Thus for every $n$ and every nonempty finite set $\mathcal F$ of fields, $(\tilde A_{n,\FF})_{\FF\in\mathcal F}$ has the distribution $\mathcal D_{A_n}$, independently of the other lengths. This is the random oracle with which Aaronson and Wigderson separate $\mathrm{NP}$ from $\mathrm{BPP}$ relative to an oracle and its extension \cite{AaronsonWigderson2008eccc}.

The \emph{upper density} of a set $S$ of positive integers is $\limsup_{m\to\infty}\lvert S\cap\{1,\dots,m\}\rvert/m$. The following quantitative form of Theorem~\ref{thm:separation} bounds the success of every machine for a single computable oracle pair.

\begin{theorem}[Success across lengths]\label{thm:oracle}
There are points $w^{(n)}\in\{0,1\}^n$, $n\ge1$, and an extension $\tilde A$ with cap two of the Boolean oracle $A=(\mathbf 1_{w^{(n)}})_{n\ge1}$, such that the maps $n\mapsto w^{(n)}$ and $(n,\FF,y)\mapsto\tilde A_{n,\FF}(y)$ are computable and every polynomial-time machine $\mathcal B$ with oracle $\tilde A$ has the following two properties. Here the \emph{success} of $\mathcal B$ at the length $n$ is the probability that $\mathcal B$ outputs $w^{(n)}_1$ on the input $1^n$.
\begin{itemize}
\item[(a)] The average of the success of $\mathcal B$ over the lengths $1,\dots,m$ tends to $1/2$ as $m\to\infty$.
\item[(b)] For every real number $\vartheta>1/2$, the set of lengths at which the success of $\mathcal B$ is at least $\vartheta$ has upper density at most $1/2$.
\end{itemize}
For this pair,
\[
 \mathrm{UP}^A\cap\mathrm{coUP}^A\not\subseteq\mathrm{BQP}^{\tilde A},
\]
as witnessed by $\{1^n:n\ge1,\ w^{(n)}_1=1\}$. Moreover, with probability one, the random Boolean oracle and its extension defined above have properties (a) and (b) for every polynomial-time machine $\mathcal B$.
\end{theorem}

The bound $1/2$ in (b) is attained when $\vartheta\le1$: the machine whose output is always $1$ has success $1$ exactly at the lengths with $w^{(n)}_1=1$, and by (a) for this machine these lengths have density $1/2$.

\begin{proof}
Fix a machine $\mathcal B$ and a nondecreasing polynomial $T$ such that the circuit of $\mathcal B$ for $1^n$ has at most $T(n)$ oracle gates. For an oracle and its extension, let $\Delta_n\in[-1,1]$ be the success of $\mathcal B$ at the length $n$ minus the probability that $\mathcal B$ outputs the other bit; the success is $(1+\Delta_n)/2$, and (a) says that $m^{-1}(\Delta_1+\dots+\Delta_m)\to0$. Steps~1 to~3 prove (a) for the random oracle with probability one, for all machines at once, through one random variable $\Xi$ of finite expectation; Step~4 selects a computable oracle at which $\Xi$ is finite; Step~5 derives (b) from (a), and Step~6 derives the statement on classes from (b).

\emph{Step 1: two lengths.} For $i<n$ we claim that $\lvert\mathbb E[\Delta_i\Delta_n]\rvert\le\min(1,96\,T(n)^2/2^n)$. Condition on the data $R$ at all lengths except $n$. Run the circuits for $1^i$ and $1^n$ on disjoint registers and XOR their outputs with the now fixed bit $w^{(i)}_1$. For a fixed oracle the trials are independent, so the resulting bit equals $w^{(n)}_1$ with probability $(1+\Delta_i\Delta_n)/2$.

Only the blocks addressing length $n$ depend on its extensions. Thus every oracle gate is affine in their answer indicators and permutes the basis for every choice of functions. Given $R$, the mark at length $n$ is uniform and the extensions over the finitely many fields accessible at that length are distributed as in Lemma~\ref{lem:average}. The affine form of that lemma with at most $2T(n)$ queries gives
\[
 \tfrac12\bigl|\mathbb E[\Delta_i\Delta_n\mid R]\bigr|
 \le 12(2T(n))^2/2^n .
\]
If the oracle gates cannot address length $n$, the left side is zero. Average over $R$ and use $|\Delta_i\Delta_n|\le1$.

\emph{Step 2: second moment.} Since $\lvert\Delta_n\rvert\le1$, Step~1 gives
\[
\mathbb E(\Delta_1+\dots+\Delta_m)^2\le m+2\sum_{n=2}^m(n-1)\min\bigl(1,96\,T(n)^2/2^n\bigr)\le m+2C,
\]
where $C\coloneqq\sum_{n\ge2}(n-1)\min(1,96\,T(n)^2/2^n)$ is finite because $T$ is a polynomial.

\emph{Step 3: all machines.} Fix a computable list of all Turing machines in which each occurs infinitely often, and let $\mathcal B_e$, on an input of length $n$, run the $e$-th of them for at most $(n+1)^e$ steps using an explicit gate list as output. On timeout or malformed output use the identity circuit on one qubit. This gives a computable list $\mathcal B_1,\mathcal B_2,\dots$ of machines such that the circuits of $\mathcal B_e$ on inputs of length $n$ have at most $(n+1)^e$ gates, and every machine writes the same circuits as some $\mathcal B_e$ on all inputs of positive length.

Let $\Delta_{e,n}$ be $\Delta_n$ for the machine $\mathcal B_e$, let $\bar\Delta_{e,k}\coloneqq k^{-2}\sum_{n\le k^2}\Delta_{e,n}$, let $C_e$ be a rational upper bound, computable from $e$, for the constant $C$ of Step~2 with $T(n)=(n+1)^e$ (the terms of that series are at most $(n-1)2^{-n/2}$ for all $n$ beyond an index computable from $e$), and put
\[
\Xi\coloneqq\sum_{e\ge1}\sum_{k\ge1}\frac{2^{-e}}{1+2C_e}\,\bar\Delta_{e,k}^{\,2}.
\]
By Step~2 with $m=k^2$, $\mathbb E\,\bar\Delta_{e,k}^{\,2}\le(k^2+2C_e)/k^4\le(1+2C_e)/k^2$, so $\mathbb E\,\Xi\le\sum_e2^{-e}\sum_kk^{-2}<2$. At an oracle with $\Xi<\infty$, for every $e$ we have $\bar\Delta_{e,k}\to0$ as $k\to\infty$, and for $k^2\le m<(k+1)^2$, since $\lvert\Delta_{e,n}\rvert\le1$ and $m-k^2\le2k$,
\[
\Bigl\lvert\frac1m\sum_{n\le m}\Delta_{e,n}\Bigr\rvert\le\lvert\bar\Delta_{e,k}\rvert+\frac2k ;
\]
hence (a) holds for every $\mathcal B_e$, and so for every machine. Since $\mathbb E\,\Xi<\infty$, the random oracle has $\Xi<\infty$, and therefore (a), with probability one.

\emph{Step 4: a computable oracle.} Enumerate the independent coordinates effectively: the points $w^{(n)}$ and the kernel elements added to $L_{\FF}A_n$ for each pair $(n,\FF)$. Each is uniform on a finite, effectively listed set. We choose one coordinate at a time, maintaining $\mathbb E[\Xi\mid C]<2$ on the event $C$ specified by the current prefix. This holds initially by Step~3 and for at least one extension of each chosen prefix by averaging.

For any such cylinder $C$ we can approximate this conditional expectation from above. The terms with $e,k\le J$ involve only finitely many circuits and coordinates, which can be listed from $J$. Their conditional mean is a finite average computable to arbitrary precision since the gates have algebraic entries. By Step~3 the remaining terms are nonnegative with total expectation at most $2^{1-J}+1/J$, so their conditional mean is at most $(2^{1-J}+1/J)/\Pr(C)$, with known positive rational denominator.

Refine these upper bounds for all next values in parallel until one is certified below $2$, breaking ties by the fixed ordering. This always terminates and defines computable points and extensions. Each finite partial sum of $\Xi$ is constant on some prefix of the resulting oracle and is therefore at most the conditional mean of $\Xi$ there. Hence $\Xi\le2$ on this oracle, giving (a).

\emph{Step 5: density.} Let $\vartheta>1/2$, let $S$ be the set of lengths at which the success of $\mathcal B$ is at least $\vartheta$, and let $\varepsilon>0$. By the law of large numbers there is an odd $\ell$ such that the majority of $\ell$ independent trials, each successful with probability at least $\vartheta$, is successful with probability at least $1-\varepsilon$. The machine that runs $\mathcal B$ independently $\ell$ times on its input and outputs the majority of the outputs, computed by NOT and Toffoli gates, has success at least $1-\varepsilon$ at every length of $S$, so its average success over the lengths $1,\dots,m$ is at least $(1-\varepsilon)\,\lvert S\cap\{1,\dots,m\}\rvert/m$. By property (a) for this machine, $(1-\varepsilon)$ times the upper density of $S$ is at most $1/2$; now let $\varepsilon\to0$. Since (b) uses only property (a) of other machines, it holds for the oracle of Step~4 and, with probability one, for the random oracle.

\emph{Step 6. Proof of Theorem~\ref{thm:separation}.} On the input $1^n$ with $n\ge1$, guess $z\in\{0,1\}^n$ and accept if $A_n(z)=1$ and $z_1=1$; reject every other input. Because $A_n$ has exactly one marked point, there is at most one accepting computation, and there is one exactly when $w^{(n)}_1=1$; so the language is in $\mathrm{UP}^A$. For the complement, guess $z$ in the same way on $1^n$ and accept if $A_n(z)=1$ and $z_1=0$, and accept without guessing every input that is not of the form $1^n$ with $n\ge1$, the empty input included; so the language is in $\mathrm{coUP}^A$. A machine that decides the language with error at most $1/3$ has success at least $2/3$ at every length, which contradicts (b).
\end{proof}

For any marked points, if, for one field $\FF$ with at least three elements and all $n$, $\tilde A_{n,\FF}$ is the multilinear extension $L_{\FF}A_n$, which is an extension with cap two, then the machine that runs the one-query algorithm of Proposition~\ref{prop:multilinear} for the first bit over $\FF$, for the length $n$, on the input $1^n$ has success $1$ at every length.

Theorem~\ref{thm:oracle} gives a computable oracle without a time bound. Even computing the first bit of $w^{(n)}$ from $1^n$ is impossible in bounded-error quantum polynomial time. Otherwise a machine could ignore its oracle and succeed with probability at least $2/3$ at every length, contradicting part~(b). Thus the language of Theorem~\ref{thm:oracle} lies outside $\mathrm{BQP}$.

The theorem leaves open whether one can test in polynomial time if a given $z\in\{0,1\}^n$ is the mark. If $A$ were decidable in polynomial time, the two nondeterministic procedures of Step~6 would need no oracle. The language would then belong to $\mathrm{UP}\cap\mathrm{coUP}$, giving $\mathrm{UP}\cap\mathrm{coUP}\not\subseteq\mathrm{BQP}$ and in particular $\mathrm P\ne\mathrm{NP}$.

\section{Simulation by standard queries}\label{sec:simulation}

In Sections~\ref{sec:polynomial} and~\ref{sec:search} we used locality to bound the degree of one acceptance probability. We now use it to reproduce the entire final state averaged over one draw from $\mathcal D_A$ held fixed throughout the run (Theorem~\ref{thm:sim}). This will give a query bound for sampling and other tasks with many possible outputs (Corollary~\ref{cor:convex}). The classical simulation recalled after Lemma~\ref{lem:locality} answers one query at a time. The quantum simulator must also preserve interference between sequences of queries.

Fix a nonempty finite set $\mathcal F$ of finite fields and a $T$-query algorithm $\mathcal A$ with space $\mathcal H$, unitaries $U_0,\dots,U_T$ and initial vector $\ket0$ as in Definition~\ref{def:algorithm}. By Lemma~\ref{lem:structure}(b), $LA+K\subseteq\mathcal Q$ is the coset of multiquadratic extensions, with $LA$ multilinear and $K$ the kernel of restriction to the cube. We write $\operatorname{tr}$ for the operator trace and $\operatorname{tr}_R$ for the partial trace over register $R$.

For $A\colon\{0,1\}^n\to\{0,1\}$, the \emph{averaged final state} of $\mathcal A$ is the density operator on $\mathcal H$
\[
\rho_{\mathcal A}(A)\coloneqq\mathbb E_{\tilde A\sim\mathcal D_A}\ket{\mathcal A(\tilde A)}\bra{\mathcal A(\tilde A)}=\frac1{\lvert K\rvert}\sum_{\kappa\in K}\ket{\mathcal A(LA+\kappa)}\bra{\mathcal A(LA+\kappa)} ;
\]
the second expression holds because $\mathcal D_A$ is the distribution of the extension oracle induced by $LA+\kappa$ with $\kappa$ uniformly distributed in $K$ (Definition~\ref{def:distribution}). For every projective measurement $(\Pi_o)_{o\in\mathrm{Out}}$ on $\mathcal H$, the number $\operatorname{tr}(\Pi_o\,\rho_{\mathcal A}(A))=\mathbb E_{\tilde A\sim\mathcal D_A}\lVert\Pi_o\ket{\mathcal A(\tilde A)}\rVert^2$ is the probability of the outcome $o$ averaged over $\mathcal D_A$.

\begin{definition}[Simulation on average]\label{def:simulates}
Let $\mathcal S$ be a Boolean query algorithm whose space is $\mathcal H\otimes\mathcal H_{\mathrm{aux}}$ for some Hilbert space $\mathcal H_{\mathrm{aux}}$, and for $A\colon\{0,1\}^n\to\{0,1\}$ let $\ket{\mathcal S(A)}$ be its state before the final measurement when it runs with the oracle $O_A$. Then $\mathcal S$ \emph{simulates $\mathcal A$ on average} if
\[
\operatorname{tr}_{\mathrm{aux}}\ket{\mathcal S(A)}\bra{\mathcal S(A)}=\rho_{\mathcal A}(A)\qquad\text{for every }A\colon\{0,1\}^n\to\{0,1\},
\]
where $\operatorname{tr}_{\mathrm{aux}}$ is the partial trace over $\mathcal H_{\mathrm{aux}}$.
\end{definition}

If $\mathcal S$ simulates $\mathcal A$ on average and ends with the measurement $(\Pi_o\otimes I)_{o\in\mathrm{Out}}$, then for every $A$ its output distribution is the output distribution of $\mathcal A$ averaged over $\mathcal D_A$. In this language, Theorem~\ref{thm:sim} asserts that every $T$-query algorithm over $\mathcal F$ is simulated on average by a Boolean query algorithm that makes exactly $2T(T+1)$ queries.

\subsection{Overview of the simulation}\label{sec:overview}

The same random extension answers every query. Independent resampling could change even the probability of agreement between two identical queries. We encode the uniform choice of $\kappa\in K$ in a superposition in a label register and control every query by that register. Discarding it at the end gives exactly the averaged final state (Lemma~\ref{lem:purification}).

Over the field $\FF$ with three elements, with $\mathcal F=\{\FF\}$, a simulator is easy to describe. There the values of the random extension outside the cube are independent uniform field elements whose joint law does not depend on $A$ (Example~\ref{ex:three}). A simulator can hold these values themselves in the register and answer a query outside the cube from the register. It answers a query at a Boolean point $z$ by reading $A(z)$ with a standard query, adding it to the answer register, and erasing it with a second standard query.

Over a larger field $\FF$, the values outside the cube, taken together, depend on $A$, so we store the independent part $\kappa$. The answer at a point $y\in\FF^n$ is then $(L_{\FF}A)(y)+\kappa_{\FF}(y)$, with $(L_{\FF}A)(y)=\sum_{z\in\{0,1\}^n}A(z)\,\delta_z(y)$. If no coordinate of $y$ is $0$ or $1$, then $\delta_z(y)\neq0$ for every Boolean point $z$, so changing any single entry of $A$ changes $(L_{\FF}A)(y)$, and this term depends on all $N$ entries of $A$. Thus even for fixed $\kappa$ no proper subset of the Boolean entries determines this answer in general.

Use Fourier bases for the answer and label registers. Adding an answer to the first register can change the relative phases of its basis vectors. For a fixed field, point and Fourier index, the phase for $LA+\kappa$ splits into a phase for $LA$ and a character evaluated at $\kappa$. In the second register this character simply permutes the basis vectors, which are themselves indexed by characters of $K$. We call these indices \emph{labels}. Each query multiplies the label by one character independently of $A$ (Lemma~\ref{lem:purified}), so the label register holds the quantum record of the queries, and after $t$ queries only products of at most $t$ such characters occur (Lemma~\ref{lem:support}).

Different sequences of queries, called words, can reach the same label. To compare their phases, choose one shortest word for each reachable label and multiply its label vector by the conjugate of that word's phase. This change of frame $\Gamma_A$ acts on the label register alone and leaves the reduced state of the algorithm unchanged. It depends on $A$ and is used only in the analysis.

In the new frame a query contributes the phase of a closed walk. Follow the shortest word to the old label, take the query step and return along the inverse of the shortest word to the new label. At step $t$ this uses at most $(t-1)+1+t=2t$ letters. Returning to the initial label means that the product character is trivial on $K$ (Lemma~\ref{lem:residual}). Its phase therefore depends on at most $2t$ bad points (Lemma~\ref{lem:charlocality}).

For the single field with three elements, a label records the sum of the Fourier indices at each point outside the cube. Boolean queries leave the label fixed and hence never occur in a shortest word. By Example~\ref{ex:three} some $h\in K$ agrees with $LA$ outside the cube, so a shortest word reaching $\lambda$ has phase $\lambda(h)$. The change of frame thus acts on reachable labels as the translation $\ket\kappa\mapsto\ket{\kappa+h}$, whose eigenvalue on $\ket\lambda$ is $\overline{\lambda(h)}$. This gives exactly the register of outside values used in the three-element example above.

To follow the run in the new frame, the simulator uses $2t$ standard queries to read the bits for the phase, applies it, erases the bits with $2t$ more queries, and updates the label (Lemma~\ref{lem:step}). The total is $2T(T+1)$. Tracing out the label register removes both the frame and the purification.

\subsection{Characters and the purified oracle}\label{sec:characters}

The answer and label registers use Fourier bases with opposite signs. We use one orthogonality argument for both. A \emph{character} of an additive group is a homomorphism to the complex unit circle. On a finite group every nontrivial character sums to zero, since translating the sum by an element where the character differs from $1$ multiplies it by that value.

For $\lvert\FF\rvert=p^k$ with $p$ prime, put
\[
\Tr_{\FF}(u)=\sum_{i=0}^{k-1}u^{p^i},\qquad
\psi_{\FF}(u)=\exp(2\pi\mathrm i\,\Tr_{\FF}(u)/p).
\]
The field trace is linear over the prime field and fixed by the $p$-th power map, which cycles its summands. It maps onto the prime field since its defining polynomial has degree $p^{k-1}<\lvert\FF\rvert$ and is nonzero. Reading the trace modulo $p$ gives the nontrivial additive character $\psi_{\FF}$, equal to $(-1)^{\Tr_{\FF}(u)}$ in characteristic two. Since multiplication by $a\ne0$ is bijective,
\begin{equation}\label{eq:orthogonality}
\sum_{u\in\FF}\psi_{\FF}(au)=\lvert\FF\rvert\,[a=0].
\end{equation}
By \eqref{eq:orthogonality}, the vectors $\ket{\hat a}=\lvert\FF\rvert^{-1/2}\sum_{u\in\FF}\overline{\psi_{\FF}(au)}\,\ket u$ for $a\in\FF$ form an orthonormal basis of the answer register. Shifting the summation index gives
\begin{equation}\label{eq:translation}
X_h\ket{\hat a}=\psi_{\FF}(ah)\ket{\hat a},\qquad a,h\in\FF .
\end{equation}
Using this basis in each answer register gives the \emph{Fourier basis} $\ket{\FF,y,\hat a}\ket v$ of $\mathcal H$, with $\ket{\FF,y,\hat a}=\ket{\FF,y}\otimes\ket{\hat a}$.

The characters of $K$ form the group $\widehat K$ under pointwise multiplication, with identity $\lambda_0\equiv1$ and inverse $\lambda^{-1}=\overline\lambda$. There are $\lvert K\rvert$ characters, since each basis vector in a prime-field basis of each factor can independently take any root of unity of order dividing the corresponding prime. Applying the same sum rule to $\overline\lambda\lambda'$ gives
\begin{equation}\label{eq:charorth}
\sum_{\kappa\in K}\overline{\lambda(\kappa)}\,\lambda'(\kappa)=\lvert K\rvert\,[\lambda=\lambda']\qquad(\lambda,\lambda'\in\widehat K).
\end{equation}

For $\FF\in\mathcal F$, $y\in\FF^n$ and $a\in\FF$, the \emph{evaluation character} of $\mathcal Q$ is
\[
\chi_{\FF,y,a}(g)=\psi_{\FF}\bigl(a\,g_{\FF}(y)\bigr).
\]
Evaluation is additive, so its composition with $\psi_{\FF}$ after scaling by $a$ is a character. Its restriction to $K$ belongs to $\widehat K$. Additivity in $a$ gives $\chi_{\FF,y,a}\chi_{\FF,y,a'}=\chi_{\FF,y,a+a'}$, with $0$ giving the identity and $-a$ the inverse. At a Boolean point $z$, $\chi_{\FF,z,a}|_K=\lambda_0$ and $\chi_{\FF,z,a}(LA)=\psi_{\FF}(a\,A(z))$ by Lemma~\ref{lem:structure}(a).

\begin{lemma}[Queries in the Fourier basis]\label{lem:fourierquery}
For every $g\in\mathcal Q$, $\FF\in\mathcal F$, $y\in\FF^n$, $a\in\FF$ and every basis vector $\ket v$ of $\mathcal H_{\mathrm{work}}$,
\[
O_g\ket{\FF,y,\hat a}\ket v=\chi_{\FF,y,a}(g)\,\ket{\FF,y,\hat a}\ket v .
\]
\end{lemma}

\begin{proof}
On this point block \eqref{eq:query} translates the answer by $g_{\FF}(y)$. Apply \eqref{eq:translation} with $h=g_{\FF}(y)$.
\end{proof}

The \emph{label register} $\mathcal H_{\mathrm{label}}=\mathbb C^K$ has the basis $(\ket\kappa)_{\kappa\in K}$. The \emph{purified oracle} on $\mathcal H_{\mathrm{label}}\otimes\mathcal H$ uses this register as its control. We also use the \emph{label basis} indexed by characters $\lambda\in\widehat K$, called \emph{labels}. Explicitly,
\[
 O^{\mathrm{pur}}_A=\sum_{\kappa\in K}\ket\kappa\bra\kappa\otimes O_{LA+\kappa},
 \qquad
 \ket\lambda=\lvert K\rvert^{-1/2}\sum_{\kappa\in K}\lambda(\kappa)\ket\kappa .
\]
The oracle is unitary on each block, and~\eqref{eq:charorth} makes the $\lvert K\rvert$ label vectors an orthonormal basis. The uniform superposition $\ket{\lambda_0}$ and this basis specialize the compressed group oracles of Grinko and Yoshida~\cite{GrinkoYoshida2025} and Foxman et al.~\cite{FoxmanLMNW2026} to $K$ acting by $\kappa\mapsto O_\kappa$. Zhandry's compressed oracle for random Boolean functions~\cite{Zhandry2019record} is another example. Related uses of characters include oracle classification~\cite{Zhandry2015qoc} and coset identification~\cite{CopelandPommersheim2021}. In our setting the coset $LA+K$ depends on the unknown table. We must account for the cost of its phase.

\begin{lemma}[Purified queries]\label{lem:purified}
For every $\lambda\in\widehat K$, $\FF\in\mathcal F$, $y\in\FF^n$, $a\in\FF$ and every basis vector $\ket v$ of $\mathcal H_{\mathrm{work}}$,
\[
O^{\mathrm{pur}}_A\ket\lambda\ket{\FF,y,\hat a}\ket v=\chi_{\FF,y,a}(LA)\,\ket{\lambda\cdot\chi_{\FF,y,a}|_K}\ket{\FF,y,\hat a}\ket v ,
\]
where $\lambda\cdot\chi_{\FF,y,a}|_K\in\widehat K$ is the pointwise product of $\lambda$ and the restriction of $\chi_{\FF,y,a}$ to $K$.
\end{lemma}

\begin{proof}
Write $\chi=\chi_{\FF,y,a}$. By Lemma~\ref{lem:fourierquery} the coefficient of $\ket\kappa$ in the label register changes as
\[
\frac{\lambda(\kappa)}{\sqrt{\lvert K\rvert}}
\ \longmapsto\ \frac{\lambda(\kappa)\chi(LA+\kappa)}{\sqrt{\lvert K\rvert}}
=\chi(LA)\,\frac{(\lambda\cdot\chi|_K)(\kappa)}{\sqrt{\lvert K\rvert}}.
\]
These are precisely the coefficients of the claimed vector.
\end{proof}

The label update is independent of $A$ and fixes every label for a Boolean query or $a=0$. Replacing each query by $O^{\mathrm{pur}}_A$ gives the \emph{purified run}. In the original basis of the label register it has a direct description in terms of the states $\ket{\mathcal A_t(g)}$ of Section~\ref{sec:polynomial}.

\begin{lemma}[Purification]\label{lem:purification}
Let $\ket{\Psi_0}\coloneqq\ket{\lambda_0}\otimes U_0\ket0$ and $\ket{\Psi_t}\coloneqq(I\otimes U_t)\,O^{\mathrm{pur}}_A\ket{\Psi_{t-1}}$ for $1\le t\le T$. Then
\[
\ket{\Psi_t}=\lvert K\rvert^{-1/2}\sum_{\kappa\in K}\ket\kappa\otimes\ket{\mathcal A_t(LA+\kappa)}\qquad\text{for }0\le t\le T,
\]
and $\operatorname{tr}_{\mathrm{label}}\ket{\Psi_T}\bra{\Psi_T}=\rho_{\mathcal A}(A)$.
\end{lemma}

\begin{proof}
The initial state $\ket{\lambda_0}$ of the label register has coefficient $\lvert K\rvert^{-1/2}$ on each $\ket\kappa$. Every step preserves these blocks and acts on $\mathcal H$ in block $\kappa$ as $U_t O_{LA+\kappa}$. Thus each block uses the same oracle throughout, giving the displayed sum. At $t=T$ the partial trace removes the cross terms and gives each diagonal term weight $1/\lvert K\rvert$, as required.
\end{proof}

\subsection{Words, the change of frame and locality}\label{sec:words}

By Lemma~\ref{lem:purified}, every query moves the label by a restricted evaluation character. To keep track of the labels that occur and of the phases that accumulate, we use words of evaluation characters.

A \emph{word} is a finite sequence $\omega=((\FF_1,y_1,a_1),\dots,(\FF_r,y_r,a_r))$ with $\FF_i\in\mathcal F$, $y_i\in\FF_i^n$ and $a_i\in\FF_i$. Here $a_i$ is a Fourier index, as in Lemma~\ref{lem:purified}, not an answer. Words have the same form as the indicator monomials of Section~\ref{sec:polynomial}, but they serve a different purpose: the \emph{character} of $\omega$ is the character
\[
\chi_\omega\coloneqq\prod_{i=1}^r\chi_{\FF_i,y_i,a_i}
\]
of $\mathcal Q$, and the empty word has the trivial character. The \emph{length} of $\omega$ is $\lvert\omega\rvert\coloneqq r$, and its queried family $Y(\omega)$ is defined as for monomials, by $Y_{\FF}(\omega)\coloneqq\{y_i : \FF_i=\FF\}$; thus $\lvert Y(\omega)\rvert\le\lvert\omega\rvert$. The concatenation $\omega\omega'$ of two words satisfies $\chi_{\omega\omega'}=\chi_\omega\chi_{\omega'}$, and the \emph{inverse word} $\omega^{-1}\coloneqq((\FF_r,y_r,-a_r),\dots,(\FF_1,y_1,-a_1))$ satisfies $\chi_{\omega^{-1}}=\overline{\chi_\omega}$ and $\lvert\omega^{-1}\rvert=\lvert\omega\rvert$. A triple $(\FF,y,a)$ is a word of length one.

The \emph{length} of a label $\lambda\in\widehat K$ is
\[
\len(\lambda)\coloneqq\min\{\lvert\omega\rvert : \omega\text{ is a word with }\chi_\omega|_K=\lambda\},
\]
with $\len(\lambda)\coloneqq\infty$ if no word has this property, and for an integer $r\ge0$ we put $\widehat K_r\coloneqq\{\lambda\in\widehat K : \len(\lambda)\le r\}$. The empty word shows that $\len(\lambda_0)=0$. If $\lambda=\chi_\omega|_K$ with $\lvert\omega\rvert\le r$, then appending $(\FF,y,a)$ to $\omega$ shows that $\lambda\cdot\chi_{\FF,y,a}|_K\in\widehat K_{r+1}$. The next lemma records the consequence for the purified run: after $t$ queries only labels of length at most $t$ occur.

\begin{lemma}[Support of the purified run]\label{lem:support}
For $0\le t\le T$, the state $\ket{\Psi_t}$ of Lemma~\ref{lem:purification} lies in $\operatorname{span}\{\ket\lambda:\lambda\in\widehat K_t\}\otimes\mathcal H$.
\end{lemma}

\begin{proof}
The initial label is $\lambda_0$. In the Fourier basis, Lemma~\ref{lem:purified} appends one evaluation character to each label word, while $I\otimes U_t$ preserves the label subspaces. The bound follows by induction.
\end{proof}

For every $\lambda\in\widehat K_T$ we fix a word $\omega_\lambda$ with $\chi_{\omega_\lambda}|_K=\lambda$ and $\lvert\omega_\lambda\rvert=\len(\lambda)$, a \emph{shortest word} for $\lambda$, chosen as a function of $\lambda$ alone, for instance the first such word in a fixed enumeration of all words; for $\lambda_0$ we take the empty word. The \emph{change of frame} is the unitary $\Gamma_A$ on $\mathcal H_{\mathrm{label}}$ that is diagonal in the label basis, with
\[
\Gamma_A\ket\lambda\coloneqq\overline{\chi_{\omega_\lambda}(LA)}\,\ket\lambda\quad\text{for }\lambda\in\widehat K_T,\qquad\Gamma_A\ket\lambda\coloneqq\ket\lambda\quad\text{for }\lambda\notin\widehat K_T .
\]
This unitary fixes $\ket{\lambda_0}$, preserves each label subspace and commutes with every operator acting on $\mathcal H$ alone. It depends on $A$ and is used only in the analysis. The simulator will implement each query in this frame directly.

\begin{lemma}[Residual words]\label{lem:residual}
Let $1\le t\le T$, $\lambda\in\widehat K_{t-1}$, $\FF\in\mathcal F$, $y\in\FF^n$ and $a\in\FF$, and put $\lambda'\coloneqq\lambda\cdot\chi_{\FF,y,a}|_K$. Then $\lambda'\in\widehat K_t$, and the \emph{residual word}
\[
\omega\coloneqq\omega_\lambda\,(\FF,y,a)\,\omega_{\lambda'}^{-1}
\]
has length $\lvert\omega\rvert\le2t$ and a character $\chi_\omega$ that is trivial on $K$. For every basis vector $\ket v$ of $\mathcal H_{\mathrm{work}}$,
\begin{equation}\label{eq:residual}
(\Gamma_A\otimes I)\,O^{\mathrm{pur}}_A\,(\Gamma_A\otimes I)^{\dagger}\,\ket\lambda\ket{\FF,y,\hat a}\ket v=\chi_\omega(LA)\,\ket{\lambda'}\ket{\FF,y,\hat a}\ket v .
\end{equation}
\end{lemma}

\begin{proof}
The word $\omega_\lambda\,(\FF,y,a)$ represents $\lambda'$ in at most $t$ letters. Thus $\lambda'\in\widehat K_t$ and $\lvert\omega\rvert\le t+\len(\lambda')\le2t$. The identity
\[
\chi_\omega=\chi_{\omega_\lambda}\,\chi_{\FF,y,a}\,\overline{\chi_{\omega_{\lambda'}}}
\]
gives both assertions. On $K$ the product is $\lambda'\overline{\lambda'}=1$. At $LA$ its three factors are exactly the phases contributed in order by $\Gamma_A^\dagger$, the query of Lemma~\ref{lem:purified} moving $\lambda$ to $\lambda'$, and $\Gamma_A$.
\end{proof}

Identity \eqref{eq:residual} holds for any choice of words $\omega_\lambda$ with $\chi_{\omega_\lambda}|_K=\lambda$; shortest words are used only for the bound $\lvert\omega\rvert\le2t$. For a query at a Boolean point $z$, the label does not move, $\lambda'=\lambda$, and $\chi_\omega=\chi_{\FF,z,a}$, whose value at $LA$ is $\psi_{\FF}(a\,A(z))$; in the new frame such a query is a query to $A$ at $z$.

Each phase in \eqref{eq:residual} depends on $A$ through at most $2t$ entries at step $t$. The next lemma is a deterministic counterpart of Lemma~\ref{lem:locality}, with the same bad sets.

\begin{lemma}[Locality of characters trivial on $K$]\label{lem:charlocality}
Let $\omega=((\FF_1,y_1,a_1),\dots,(\FF_r,y_r,a_r))$ be a word whose character $\chi_\omega$ is trivial on $K$, and let $B\coloneqq B(Y(\omega))$ be the bad set of its queried family (Definition~\ref{def:goodbad}). For $\FF\in\mathcal F$ let $\ell_{\FF}\colon\mathcal Q_{\FF}\to\FF$ be the $\FF$-linear map $\ell_{\FF}(g)\coloneqq\sum_{i\colon\FF_i=\FF}a_i\,g(y_i)$. Then $\lvert B\rvert\le\lvert\omega\rvert$, and for every $A\colon\{0,1\}^n\to\{0,1\}$ and every $\kappa\in K$,
\begin{equation}\label{eq:charlocality}
\chi_\omega(LA+\kappa)=\chi_\omega(LA)=\prod_{\FF\in\mathcal F}\psi_{\FF}\Bigl(\sum_{z\in B}\ell_{\FF}(\delta_z)\,A(z)\Bigr),
\end{equation}
where the values $A(z)$ are read in $\FF$. In particular, $\chi_\omega(LA)$ depends only on the restriction of $A$ to $B$, and $B$ and the coefficients $\ell_{\FF}(\delta_z)$ are determined by $\omega$ alone.
\end{lemma}

\begin{proof}
Lemma~\ref{lem:counting} gives $\lvert B\rvert\le\lvert Y(\omega)\rvert\le\lvert\omega\rvert$. Grouping the factors by field gives
\begin{equation}\label{eq:wordchar}
\chi_\omega(g)=\prod_{\FF\in\mathcal F}\psi_{\FF}\bigl(\ell_{\FF}(g_{\FF})\bigr)\qquad(g\in\mathcal Q).
\end{equation}
Apply this identity to elements of $K$ supported in one factor $\FF$. Since $\chi_\omega|_K=1$, the character $\psi_{\FF}$ is trivial on $\ell_{\FF}(K_{\FF})$. This image is an $\FF$-linear subspace of $\FF$, so it must be zero, as $\psi_{\FF}$ is nontrivial.

For $z\notin B$, the toggle $u_{\FF,z}$ vanishes at every queried point of its field and satisfies $u_{\FF,z}-\delta_z\in K_{\FF}$. Hence $\ell_{\FF}(\delta_z)=\ell_{\FF}(u_{\FF,z})=0$. Expanding $L_{\FF} A=\sum_z A(z)\delta_z$ now gives
\[
\ell_{\FF}(L_{\FF} A+\kappa_{\FF})=\ell_{\FF}(L_{\FF} A)=\sum_{z\in B}A(z)\ell_{\FF}(\delta_z).
\]
Substituting in \eqref{eq:wordchar} proves \eqref{eq:charlocality}, with $B$ and all coefficients fixed by $\omega$.
\end{proof}

\subsection{The simulator}\label{sec:simulator}

We implement the phase in \eqref{eq:residual} by loading its inputs, applying a diagonal unitary and undoing the load. The label is moved last, so the same controls are available throughout this computation.

Use the registers $\mathcal H_{\mathrm{label}}\otimes\mathcal H\otimes\mathcal H_{\mathrm{slots}}$, where $\mathcal H_{\mathrm{slots}}$ consists of $2T$ standard address--bit pairs (Section~\ref{sec:boolean}), initially all zero in the state $\ket{0_{\mathrm{slots}}}$. The label and the slots together form the auxiliary space. Write $\ket b=\ket\lambda\ket{\FF,y,\hat a}\ket v$ for a basis vector of the first two registers.

Fix $1\le t\le T$. For $\lambda\in\widehat K_{t-1}$ let $\omega$ be the residual word of Lemma~\ref{lem:residual}. List $B(Y(\omega))$ in lexicographic order and pad with copies of $0^n$ to obtain $2t$ addresses $\xi_j(b)$. For $2t$ bits $\sigma$, let $\varphi_t(b;\sigma)$ be the right side of \eqref{eq:charlocality} with those bits substituted in list order, ignoring padding. By Lemma~\ref{lem:charlocality} the list fits, both prescriptions are independent of $A$, and
\begin{equation}\label{eq:phase}
\varphi_t\bigl(b;A(\xi_1(b)),\dots,A(\xi_{2t}(b))\bigr)=\chi_\omega(LA).
\end{equation}
For other labels take all addresses zero and phase one.

Let $L_{t,A}$ first XOR the address list into the first $2t$ slots, controlled by $\ket b$, and then apply $O_A$ to each of these slots. Let $\Phi_t$ multiply by $\varphi_t(b;\sigma)$ for the current first $2t$ value bits $\sigma$, and let $\Lambda$ replace $\lambda$ by $\lambda\cdot\chi_{\FF,y,a}|_K$. The load and the label update permute the full basis, the latter by group multiplication for fixed $(\FF,y,a)$. The phase has modulus one. Thus
\[
S_t\coloneqq\Lambda L_{t,A}^{\dagger}\Phi_t L_{t,A}
\]
is unitary and costs $4t$ queries, $2t$ each for the load and its inverse since $O_A$ is self-inverse. All operations except the standard queries are independent of $A$.

\begin{lemma}[One step]\label{lem:step}
Let $1\le t\le T$. For every vector $\ket\Psi\in\operatorname{span}\{\ket\lambda:\lambda\in\widehat K_{t-1}\}\otimes\mathcal H$,
\[
S_t\bigl(\ket\Psi\otimes\ket{0_{\mathrm{slots}}}\bigr)=\bigl((\Gamma_A\otimes I)\,O^{\mathrm{pur}}_A\,(\Gamma_A\otimes I)^{\dagger}\ket\Psi\bigr)\otimes\ket{0_{\mathrm{slots}}} .
\]
\end{lemma}

\begin{proof}
Start with $\ket b\ket{0_{\mathrm{slots}}}$ and $\lambda\in\widehat K_{t-1}$. By \eqref{eq:phase}, $\Phi_t$ multiplies the loaded basis vector by $\chi_\omega(LA)$. Since the label is still $\lambda$, $L_{t,A}^{\dagger}$ uses the same address list and restores the slots to zero. Now $\Lambda$ changes $\lambda$ to $\lambda'$, giving \eqref{eq:residual}. Linearity gives the result on the stated subspace.
\end{proof}

\begin{proof}[Proof of Theorem~\ref{thm:sim}]
Start $\mathcal S$ in $\ket{\lambda_0}\ket0\ket{0_{\mathrm{slots}}}$, apply $U_0$ on $\mathcal H$, and for $t=1,\dots,T$ apply $S_t$ followed by $U_t$ on $\mathcal H$. The state after $U_t$ is
\begin{equation}\label{eq:claim}
\ket{\Psi^{\mathcal S}_t}=\bigl((\Gamma_A\otimes I)\ket{\Psi_t}\bigr)\otimes\ket{0_{\mathrm{slots}}}.
\end{equation}
Indeed, $\Gamma_A$ fixes the initial label. Assuming \eqref{eq:claim} at $t-1$, Lemma~\ref{lem:support} and diagonality of $\Gamma_A$ put the preceding state in the subspace of Lemma~\ref{lem:step}, with clean slots. The inverse frame in that lemma cancels the preceding $\Gamma_A$, and the new $\Gamma_A$ commutes with $U_t$. This proves \eqref{eq:claim} by induction.

At $t=T$, tracing out the auxiliary registers removes the clean slots and the unitary on the possibly entangled label register. Lemma~\ref{lem:purification} gives the required reduced state $\rho_{\mathcal A}(A)$. We finish with the measurement $(\Pi_o)$ of $\mathcal A$ on $\mathcal H$. The cost is exactly $\sum_{t=1}^T4t=2T(T+1)$.
\end{proof}

\subsection{Consequences and limits}\label{sec:consequences}

We now derive the consequence of Theorem~\ref{thm:sim} for tasks with a convex success condition. A \emph{task} consists of a finite set $\mathrm{Out}$ of outputs, a domain $\mathcal X\subseteq\{0,1\}^N$, and, for each $A\in\mathcal X$, a convex set $\mathcal V_A$ of probability distributions on $\mathrm{Out}$, the acceptable output distributions. A Boolean query algorithm \emph{solves} the task if its output distribution lies in $\mathcal V_A$ for every $A\in\mathcal X$; an algorithm over $\mathcal F$ solves it with cap $c$ if its output distribution lies in $\mathcal V_A$ for every $A\in\mathcal X$ and every extension oracle of $A$ over $\mathcal F$ with cap $c$.

\begin{corollary}\label{cor:convex}
Let $\mathcal F$ be a nonempty finite set of finite fields and let $c\ge2$. For every partial Boolean function $f$,
\[
\tilde Q_{\mathcal F,c}(f)\ \ge\ \tfrac12\Bigl(\sqrt{1+2Q(f)}-1\Bigr),
\]
where $Q(f)$ is the bounded-error quantum query complexity of $f$ in the standard model. More generally, consider a task whose success condition is, for each input, a convex set of output distributions; examples are computing a function, a promise problem or a relation with probability at least $2/3$, and sampling within a given total-variation distance of a target distribution. If a $T$-query algorithm over $\mathcal F$ solves such a task for every extension oracle with cap $c$, then a quantum algorithm with $2T(T+1)$ standard queries solves the same task.
\end{corollary}

For functions and relations the acceptable distributions satisfy a linear inequality on the probability of a correct answer. For sampling they form a ball in total variation distance. All these sets are convex.

\begin{proof}[Proof of Corollary~\ref{cor:convex}]
Suppose $\mathcal A$ solves the task with $T$ queries and cap $c\ge2$. For each $A\in\mathcal X$, every oracle in the support of $\mathcal D_A$ has cap $2\le c$, so each corresponding output distribution lies in $\mathcal V_A$. Theorem~\ref{thm:sim} and Definition~\ref{def:simulates} realize their average with the final measurement of $\mathcal A$ and $2T(T+1)$ standard queries. Convexity puts this average in $\mathcal V_A$.

In particular, taking $T=\tilde Q_{\mathcal F,c}(f)$ for a partial Boolean function gives $Q(f)\le2T(T+1)$, or $1+2Q(f)\le(2T+1)^2$. Taking square roots gives the stated bound.
\end{proof}

The proof uses only that the output distribution of $\mathcal A$ lies in $\mathcal V_A$ for every oracle in the support of $\mathcal D_A$. For $c=2$ this support contains every admissible extension oracle. For larger caps it may be a proper subset.

For a partial Boolean function put $d=\bdeg_{1/3}(f)$. The numerical bound in Corollary~\ref{cor:convex} exceeds $d/2$ exactly when $2Q(f)>d(d+2)$. For search it gives only order $N^{1/4}$, since Grover's algorithm uses $O(\sqrt N)$ standard queries. The simulation also covers relations and sampling tasks beyond the scope of Theorem~\ref{thm:degree}.

\begin{remark}[Answers encoded in binary]\label{rem:xor}
Suppose that the extension oracle is accessed through a query that adds, bitwise modulo two, an injective binary encoding $\mathrm{enc}_{\FF}(\tilde A_{\FF}(y))$ of the answer to a register of bits. By Remark~\ref{rem:model}(iii), the lower bounds of Theorems~\ref{thm:search} and~\ref{thm:degree} hold for this query form. Theorem~\ref{thm:sim} uses the additive form, and such a query is realized by two additive queries. Starting from $\ket{\FF,y,0}$ in the query register, one additive query gives $\ket{\FF,y,\tilde A_{\FF}(y)}$; a unitary that does not depend on the oracle adds $\mathrm{enc}_{\FF}(u)$ to the register of bits and replaces $\ket{\FF,y,u}$ by $\ket{\FF,y,-u}$, for every $u\in\FF$; and a second additive query maps $\ket{\FF,y,-\tilde A_{\FF}(y)}$ to $\ket{\FF,y,0}$. Here the point register of the given algorithm is identified with the span of the vectors $\ket{\FF,y,0}$ in $\mathcal H_{\mathrm{query}}$, its register of bits becomes part of the workspace, and its unitaries are extended by the identity on the orthogonal complement; since the answer registers are in the state $\ket0$ before and after each encoded query, the final state is that of the given algorithm for every oracle. Hence an algorithm with $T$ such queries is a $2T$-query algorithm in the sense of Definition~\ref{def:algorithm}, and Theorem~\ref{thm:sim} simulates it on average with $2\cdot2T(2T+1)=4T(2T+1)$ standard queries.
\end{remark}

\begin{remark}[Intermediate measurements]\label{rem:measurements}
Suppose that $\mathcal A$ measures between queries and chooses its later operations according to the outcomes, with at most $T$ queries on every branch. Remark~\ref{rem:deferral} converts it into a $T$-query algorithm in the sense of Definition~\ref{def:algorithm} with the same output distribution for every oracle, and Theorem~\ref{thm:sim} applies to the converted algorithm.
\end{remark}

\begin{remark}[Limits of the simulation]\label{rem:limits}
(i) The simulator needs no sample of the extension as input. It reproduces the state averaged over $\mathcal D_A$. In general this need not be the state for a prescribed extension, such as $LA$. (ii) The guarantee uses cap two. With only the two-element field there is just one extension function for every cap, so the simulation remains exact for cap one. Over larger fields Proposition~\ref{prop:multilinear} shows why the distinction matters. (iii) The number $2T(T+1)$ comes from the construction, which uses $4t$ queries at step $t$ because the residual words, and with them the bad sets, are bounded only by $2t$. (iv) The simulation is not efficient in time, and as constructed it is not efficient in space: the label register has dimension $\lvert K\rvert=\prod_{\FF\in\mathcal F}\lvert\FF\rvert^{3^n-2^n}$, although only labels in $\widehat K_T$ ever carry amplitude (Lemma~\ref{lem:support} and the proof of Theorem~\ref{thm:sim}), and the shortest words, bad sets and phase functions are found by exhaustive search, which involves no queries.
\end{remark}

\subsection{The cost of reproducing the intermediate states}\label{sec:stepcost}

At step $t$ our simulator reads and erases at most $2t$ table entries. The choice of shortest words determines which entries it reads. We give an algorithm whose intermediate states force a quadratic cost for every such choice. Two query histories reach the same label. Their relative phase depends on many table entries, although the state just before they meet is independent of the table.

Fix the shortest words independently of $A$, as in Section~\ref{sec:words}. Starting from the prescribed initial state, a simulator must reproduce the joint state of the label and algorithm registers in~\eqref{eq:claim} after each $U_t$. No other classical or quantum information passes between steps. Step $t$ is a channel implemented with a fixed number $q_t$ of standard queries to $A$ and gates independent of $A$. It may use fresh private registers, which it discards. The cost is $\sum_{t=1}^T q_t$. For every Boolean table, we allow trace distance at most $1/10$ from the ideal joint state after each step. Trace distance is half the trace norm of the difference of density operators.

\begin{proposition}[Intermediate states]\label{prop:stepcost}
Over the single field $\mathbb F_5$, for $8\le T\le N$, there is a $T$-query algorithm for which every such simulator uses $\Omega(T^2)$ standard queries in total, for every choice of shortest words.
\end{proposition}

\begin{proof}
Put $d\coloneqq\lfloor\log_2 T\rfloor$, $m\coloneqq 2^d$, $h\coloneqq m/2$ and $Z\coloneqq\{0,1\}^d\times\{0\}^{n-d}$. Write $V_A\coloneqq(\Gamma_A\otimes I)O^{\mathrm{pur}}_A(\Gamma_A^\dagger\otimes I)$ for the query in~\eqref{eq:residual}. We first describe the transition we need and explain its cost. We then construct the two histories that realize it.

\emph{A repeated transition.}
After $h-1$ queries the ideal joint state will be a fixed equal superposition $\ket{X_*}$ of two basis vectors, distinguished by a branch bit in the workspace. Applying $V_A$ sends them to two fixed basis vectors up to phases, with relative phase
\[
 f(A)=\zeta^{\sum_{z\in Z}c_z A(z)},\qquad
 \zeta\coloneqq\exp(2\pi\mathrm i/5),\qquad c_z\in\mathbb F_5\setminus\{0\}.
\]
Let $J_0$ negate the Fourier index in the answer register. Negation inverts the additive query and commutes with the change of frame, so $J_0V_AJ_0=V_A^\dagger$. Choose the algorithm's unitary after each query from step $h$ onwards to be $J_0$. Since $(J_0V_A)^2=I$, the ideal input is $\ket{X_*}$ at steps $h,h+2,\ldots$.

\emph{Cost of each forward step.}
Fix such a step $t$. Since only the joint state passes between steps, we can run step $t$ in isolation on $\ket{X_*}$ with just its $q_t$ queries. By contractivity, replacing the actual input by $\ket{X_*}$ changes the output by at most $1/10$ in trace distance. The actual output has error at most $1/10$, so the new output has error at most $1/5$. Project onto the equal superposition of the two target vectors after $J_0$, omitting their phases. This fixed projection gives ideal probability $(1+\operatorname{Re} f(A))/2$.

The probability in the isolated run is therefore within $1/5$ of this value and has degree at most $2q_t$~\cite{BealsBCMW2001}. Indeed, each query conjugates the density matrix by a matrix affine in $A$, raising the degree by at most two. The other operations, including the partial trace, are fixed linear maps.

Some coefficient $c$ occurs $k\ge m/4$ times. Keep these $k$ bits and set all others to zero. Symmetrization (Lemma~\ref{lem:symmetrization}) gives a polynomial of degree at most $2q_t$ approximating $(1+\cos(2\pi cj/5))/2$ within $1/5$ at every weight $0\le j\le k$. Choose $r\in\{1,2\}$ with $cr=\pm2$ in $\mathbb F_5$. At weights $5i$ and $5i+r$ in this range the ideal probabilities are $1$ and $(1+\cos(4\pi/5))/2<1/10$. Even with the allowed error they lie on opposite sides of $1/2$. The polynomial therefore crosses $1/2$ on $\Omega(k)$ disjoint intervals. Thus $q_t=\Omega(m)$ at each of at least $(T-h+1)/2$ steps. Since $T/2<m\le T$, this gives the bound.

\emph{A matrix description of the labels.}
For $y\in\mathbb F_5^n$ write $v_y\coloneqq(\delta_z(y))_{z\in\{0,1\}^n}$. Omitting the field from the letters, associate to a word $\omega$ the matrix
\[
 M(\omega)\coloneqq\sum_{(y,a)\text{ in }\omega}a v_yv_y^\top
\]
over $\mathbb F_5$, counting each occurrence. Its rank is at most $|\omega|$. Write $\ell_\omega(g)\coloneqq\sum_{(y,a)\text{ in }\omega} a g(y)$, so $\chi_\omega(g)=\zeta^{\ell_\omega(g)}$. Then $M(\omega)_{ij}=\ell_\omega(\delta_i\delta_j)$ for Boolean vertices $i,j$.

Two words have the same label precisely when their matrices agree off the diagonal. Indeed, the products $\delta_i\delta_j$ span the multiquadratic polynomials, as each monomial factors into two multilinear monomials. For a polynomial in $K$, evaluation at each vertex forces the corresponding diagonal coefficient in such an expansion to vanish. Thus the off-diagonal products span $K$, and equality of labels is equality of the functionals there. Also, with $\mathbf 1$ the all-ones vector, $\ell_\omega(LA)=(M(\omega)\mathbf 1)^\top A$ since the Lagrange values sum to one.

\emph{Two representatives.}
First work in $d$ variables. In one variable $v_2=(-1,2)^\top$ and $v_3=(-2,3)^\top$ form a basis. Put $B\coloneqq v_2v_2^\top$ and $C\coloneqq 3v_3v_3^\top$. Then
\[
 D\coloneqq B+C=\operatorname{diag}(3,1),\qquad
 J\coloneqq(B-C)D^{-1}=\begin{pmatrix}3&1\\2&2\end{pmatrix},\qquad J^2=I .
\]
Let $P$ be the sum of the terms of $(B+C)^{\otimes d}$ with an even number of factors $C$, and $Q$ the negative of the sum of the odd terms. Each is the matrix of a word of length $h$, since the columns $v_y$ factor by coordinate. With $D_d\coloneqq D^{\otimes d}$ we have
\[
 P-Q=D_d,\qquad 2PD_d^{-1}=J^{\otimes d}+I,\qquad
 2QD_d^{-1}=J^{\otimes d}-I .
\]
Thus the two words have the same label. Appending $n-d$ zeros to every query point embeds both matrices on the face $Z$ with zero entries elsewhere.

\emph{Only two possible matrices.}
Suppose that $M$ represents this label and has rank at most $h$. Its principal block $M_0$ on $Z$ agrees with $P$ off the diagonal. Put $R\coloneqq J^{\otimes(d-1)}$. Then $R^2=I$, every entry of $R$ is nonzero, and for diagonal $h\times h$ matrices $X,Y$,
\[
 2M_0D_d^{-1}=\begin{pmatrix}3R+X&R\\2R&-3R+Y\end{pmatrix}.
\]
The upper right block is invertible. Thus $M_0$ has rank $h$. All entries joining $Z$ to its complement vanish, so the diagonal block outside $Z$ is zero. Eliminating with the upper right block gives
\[
 2R=(-3R+Y)R(3R+X),\qquad R=3(Y-X)+YRX .
\]
Off the diagonal this says $Y_{ii}X_{jj}=1$ for $i\ne j$. Since $h\ge4$, for any two columns there is a row off the diagonal in both, so $X=xI$ and $Y=x^{-1}I$. The diagonal gives $x=x^{-1}$, hence $x=\pm1$. Thus the only possible matrices are $P$ and $Q$ on $Z$, and the common label has length exactly $h$.

\emph{Preparing the two histories.}
From each of the two explicit words delete its last letter. For either prefix, every shortest representative of its label has exactly the matrix of the prefix. Indeed, appending the deleted letter to the representative restores the common label in at most $h$ letters. If this gave the other matrix, the representative's matrix would be that other matrix minus the deleted summand, of rank $h+1$. The tensor products of $v_2,v_3$ form a basis on the face, so these $h+1$ nonzero summands become distinct diagonal entries under one congruence. The representative has length at most $h-1$, a contradiction.

Use a branch bit in equal superposition to select one of the two words. On each branch, fixed permutations of the Fourier basis set the successive query letters. By~\eqref{eq:residual}, the phases telescope along any prefix $\omega$ ending at label $\lambda$, leaving $\chi_\omega(LA)\overline{\chi_{\omega_\lambda}(LA)}$. For both prefixes of length $h-1$ this phase is one by the matrix identity just proved. With the last letters ready, the state is the required $\ket{X_*}$. On the next query the branches reach the same label, so the representative cancels from their relative phase. The coefficients are $(P-Q)\mathbf 1$ on the face, all nonzero since $P-Q=D_d$. This completes the construction.
\end{proof}

In particular, at step $h$ the chosen representative of the common label has matrix $P$ or $Q$. One branch therefore has phase one and the other depends on all $2h$ bits. On the latter branch's basis input, the exact vector identity of Lemma~\ref{lem:step} fixes an output amplitude to $f(A)$ or its conjugate. This has degree $m$, since
\[
 f(A)=\prod_{z\in Z}\bigl(1+(\zeta^{c_z}-1)A(z)\bigr).
\]
By the amplitude argument of Beals et al.~\cite{BealsBCMW2001}, each standard query raises the degree of an amplitude by at most one. Thus this identity alone requires at least $m$ queries at that step.

The repeated pairs of queries cancel. A simulator asked only for the averaged final state can skip them. The proposition also leaves open simulations that retain additional information about $A$ between steps.

\section{Concluding remarks}\label{sec:conclusion}

For every degree bound $c\ge2$, queries outside the Boolean cube save at most a constant factor in the search for a unique marked point, even if only its first bit is requested. This answers the finite-field $\mathrm{BQP}$ search question of Aaronson and Wigderson~\cite{AaronsonWigderson2008eccc}. The sharp bound comes from applying locality to the acceptance probability. The same argument gives an average-case bound strong enough to select a computable pair of oracles for all input lengths.

Aaronson and Wigderson~\cite{AaronsonWigderson2008eccc,AaronsonWigderson2009} introduced algebrization to capture the use of arithmetization in results such as $\mathrm{IP}=\mathrm{PSPACE}$~\cite{LFKN1992,Shamir1992}. In their framework an inclusion $\mathcal C\subseteq\mathcal D$ algebrizes if $\mathcal C^A\subseteq\mathcal D^{\tilde A}$ for every Boolean oracle $A$ and every allowed extension $\tilde A$. With the quantum access specified in Section~\ref{sec:oracle}, Theorem~\ref{thm:separation} shows that neither $\mathrm{UP}\cap\mathrm{coUP}\subseteq\mathrm{BQP}$ nor $\mathrm{NP}\cap\mathrm{coNP}\subseteq\mathrm{BQP}$ algebrizes. The corresponding questions without oracles remain open.

Locality also yields an exact simulation of the averaged final state using $2T(T+1)$ standard queries. Our lower bound for the intermediate states (Proposition~\ref{prop:stepcost}) leaves open the cost of preparing that final state directly.

The appendix discusses two variants of search. We leave three questions open.
\begin{itemize}
\item \emph{The integer case.} Aaronson and Wigderson prove that deciding whether $A$ has a marked point takes exponentially many deterministic queries of polynomial bit length to a multiquadratic extension over the integers. They explain why this yields no oracle separation: their definition of such extensions bounds answer bit length by a fixed polynomial in query bit length, but in their adversary construction, answer bit length grows with the number and bit length of the queries. They ask whether the lower bound holds under this requirement \cite{AaronsonWigderson2008eccc}. Our arguments rely on the uniform distribution on the finite set of multiquadratic extensions over a finite field and do not apply there as they stand.
\item \emph{The cost of simulation.} Can every $T$-query algorithm be simulated on average with $O(T)$ standard queries? By the argument of Corollary~\ref{cor:convex}, it would imply $\tilde Q_{\mathcal F,c}(f)=\Omega(Q(f))$ for every partial Boolean function $f$ and every $c\ge2$.
\item \emph{Constants.} For $n\ge2$ and every cap $c\ge2$, the quantum algebraic query complexity of computing the first bit of the marked point is at least $\sqrt{N/56}$ (Theorem~\ref{thm:search}), and that of search is at least $\sqrt{N/10}-1/2$ (Corollary~\ref{cor:verification}); both are at most $2\lfloor(\pi/4)\sqrt N\rfloor$, and at most $\lfloor(\pi/4)\sqrt N\rfloor$ when $\mathcal F$ contains a field of characteristic two (Proposition~\ref{prop:grover}). We do not know the optimal constants or whether non-Boolean queries save a constant factor over the best algorithm restricted to Boolean points at the same error probability.
\end{itemize}

\appendix
\section{Two variants of the search problem}\label{app:variants}

\paragraph{Certifying absence.}
Fix a nonempty finite set $\mathcal F$ of finite fields. Suppose a randomized classical verifier reads an $s$-bit proof and makes at most $T$ adaptive queries to an extension oracle over $\mathcal F$ with cap $c\ge2$. For every extension of the zero table some proof must give acceptance probability at least $2/3$. For every extension of a table with one mark every proof must give acceptance probability at most $1/3$. Then
\[
                     (s+1)T=\Omega(N).
\]
The proof of absence may depend on the whole extension. Aaronson and Wigderson~\cite{AaronsonWigderson2008eccc} used Klauck's Merlin--Arthur communication lower bound for Disjointness~\cite{Klauck2003} to separate $\mathrm{coNP}^A$ from $\mathrm{MA}^{\tilde A}$. Our bound $(s+1)T=\Omega(N)$ concerns the corresponding decision version of search, with an empty marked set in place of an empty intersection. For $s$ bounded by a polynomial in $n$, it gives $T=\Omega(N/(s+1))=2^{\Omega(n)}$.

Repeat the verification an odd $r=O(s+1)$ times with independent coins, keeping the proof and extension fixed. For a sufficiently large constant in $r$, a Chernoff bound gives majority error at most $\eta=2^{-s-2}$ for a good proof of absence and for every proof on a table with one mark. Now choose the proof uniformly and independently of the extension. For the zero table and an extension drawn from $\mathcal D_{\mathbf 0}$ the acceptance probability $P_0$ is at least $(1-\eta)2^{-s}$.

Fix the proof and coins. Each accepting transcript specifies the answers at a family $Y$ of at most $rT$ points. Even with adaptive queries, these answers force that same transcript. By Lemma~\ref{lem:locality} its probability is unchanged under $\mathcal D_{\mathbf 1_z}$ whenever $z\notin B(Y)$. Average over a uniform mark $z$, sum over the disjoint accepting transcripts, and average over proofs and coins. Since $|B(Y)|\le rT$, soundness gives
\[
          \eta\ge (1-rT/N)P_0,\qquad
          rT/N\ge 1-2^s\eta/(1-\eta)\ge 2/3 .
\]
Since $r=O(s+1)$, the claim follows.

\paragraph{Agreement on a common subfield.}
Suppose the cap is two and the two fields are $\mathbb F_3$ and $E=\mathbb F_{3^m}$. Require the extensions to agree on $\mathbb F_3^n$. Interpolation in each variable forces them to be the same polynomial over $E$, so all its coefficients lie in $\mathbb F_3$.

For $n\ge3$, take $d=\lfloor\log_3 n\rfloor$, $m=3^d$, and an element $\alpha$ of degree $m$ over $\mathbb F_3$, for example a generator of $E^\times$. Fix the last $n-d$ coordinates to a Boolean string $b$. One query at $(\alpha,\alpha^3,\ldots,\alpha^{3^{d-1}},b)$ returns
\[
 \sum_{e\in\{0,1,2\}^d} a_e(b)\,\alpha^{\sum_{i=1}^d e_i3^{i-1}},
\]
where $a_e(b)$ are the coefficients of the restricted polynomial. The exponents run once through $0,\ldots,m-1$. Reading the power basis therefore recovers every coefficient and all $2^d=\Theta(n^{\log_3 2})$ Boolean entries in this block.

The field pair varies with $n$, and an answer has $O(n)$ bits. Grover search~\cite{BoyerBHT1998,Grover1996} over the $N/2^d$ blocks takes $O(\sqrt{N/2^d})=o(\sqrt N)$ queries for a unique mark. Each phase test reads and uncomputes one block, and one final query gives the address within it. Reading all blocks gives exact parity in $N/2^d=o(N)$ queries. Parity has bounded approximate degree $N$, since a lower-degree polynomial is orthogonal on the cube to the product of all $N$ signs, whereas an approximant recentered to signs has positive correlation with that product. Thus both the search bound and the bounded-approximate-degree bound fail under this compatibility condition.

\end{document}